\documentclass[aps,prx,reprint,superscriptaddress,nofootinbib,longbibliography,floatfix]{revtex4-2}
\usepackage{booktabs}
\usepackage{amsmath}
\usepackage{graphicx}
\usepackage{xcolor}
\usepackage{url}
\newcommand{\data}[1]{\par\medskip\noindent\textbf{Data availability.}~#1\par}

\begin{document}
\title{A trapped-ion simulation stack driven by timing-accurate ARTIQ emulation}
\author{Duanyang Wang}
\email{duanyang.wang@duke.edu}
\affiliation{Duke Quantum Center, Duke University, Durham, North Carolina, 27701}
\affiliation{Department of Physics, Duke University, Durham, North Carolina, 27708}

\author{Lu Qi}
\affiliation{Duke Quantum Center, Duke University, Durham, North Carolina, 27701}
\affiliation{Department of Electrical and Computer Engineering, Duke University, Durham, North Carolina, 27708}

\author{Yuanheng Xie}
\affiliation{Joint Quantum Institute, University of Maryland, College Park, Maryland, 20742}
\affiliation{Department of Physics, University of Maryland, College Park, Maryland, 20742}
\affiliation{National Quantum Laboratory (QLab), University of Maryland, College Park, Maryland, 20742}

\author{Norbert M. Linke}
\affiliation{Duke Quantum Center, Duke University, Durham, North Carolina, 27701}
\affiliation{Department of Physics, Duke University, Durham, North Carolina, 27708}
\affiliation{Joint Quantum Institute, University of Maryland, College Park, Maryland, 20742}
\affiliation{Department of Physics, University of Maryland, College Park, Maryland, 20742}
\affiliation{National Quantum Laboratory (QLab), University of Maryland, College Park, Maryland, 20742}

\author{Kenneth R. Brown}
\email{kenneth.r.brown@duke.edu}
\affiliation{Duke Quantum Center, Duke University, Durham, North Carolina, 27701}
\affiliation{Department of Physics, Duke University, Durham, North Carolina, 27708}
\affiliation{Department of Electrical and Computer Engineering, Duke University, Durham, North Carolina, 27708}
\affiliation{Department of Chemistry, Duke University, Durham, North Carolina, 27708}

\date{\today}

\begin{abstract}
Predicting the behavior of a trapped-ion quantum processor requires modeling not only the atomic dynamics, but also the timing and internal state evolution of the control system.
While ARTIQ (Advanced Real-Time Infrastructure for Quantum physics) is a widely used control system, existing simulators of its programs treat control sequences functionally and omit real-time device-level states that can alter the fields delivered to the ions.
Here, we present a hardware-accurate trapped-ion simulation stack that combines cycle-level emulation of compiled ARTIQ control programs with reusable physical models parameterized by independent apparatus calibrations.
We validate this framework against hardware logic records and the signals from a single $^{171}$Yb$^{+}$ ion, reproducing Ramsey phase shifts across synthesizer frequency steps and resets, multilevel off-resonant light shifts, coherent rotation errors, and photon-count statistics in measurement-based feedback loops.
We extend this program to sequence design on a simulated $^{40}$Ca$^{+}$ system, by using a detailed description of joint internal-motional gate dynamics to diagnose and compensate coherent light-shift errors in a M\o lmer--S\o rensen gate and simulate a complete seven-qubit Steane code error-correction round.
We show that control decoherence channels and shelving errors dominate the logical failure probability over entangling-gate infidelities, and that a stochastic Pauli approximation underestimates the cost of omitting the program's phase corrections.
Finally, by deploying large-language-model agents on the stack, we demonstrate a workflow for parallel, hardware-free experimental development and protocol verification.
\end{abstract}
\maketitle

\section{Introduction}

Numerical simulations are critical in experimental design~\cite{Li2022qutip,Heussen2023}.
In trapped-ion experiments, programs running on control hardware generate laser and microwave fields, as well as electrode voltages that control the ions' internal states and motion.
ARTIQ (Advanced Real-Time Infrastructure for Quantum physics) is a commonly used framework for programming and timing these hardware operations~\cite{kasprowicz2020}.
Simulating experiments requires predicting how control programs generate the fields applied to the ions and how the resulting ion dynamics produce the measured signals.
Established physical models can be reused across programs, with apparatus descriptions and calibrations providing parameters for different control devices and ion species~\cite{Li2022qutip,IonSimDocumentation,Schindler2013Processor}.

Existing programming interfaces allow quantum circuit programs to be executed on hardware~\cite{Dalvi2022DPS} and simulated with calibrated physical error models~\cite{Brown2023Quantinuum}.
Pulse-level simulators calculate how a physical system evolves under specified control waveforms and noise~\cite{Li2022qutip,Rossignolo2026Atomic}.
Models of control electronics can predict how the waveform delivered to an apparatus differs from the specified waveform~\cite{Rossignolo2026Atomic}.
For ARTIQ control programs, DAX.sim provides functional simulation by executing experiment routines as Python functions and modeling device signals on the program timeline.
It does not model the real-time input/output engine that delivers commands to the devices~\cite{Riesebos2022sim}.

Here we present a trapped-ion simulation stack that executes compiled ARTIQ programs and reconstructs the signals produced by control devices on the experimental timeline.
The emulation determines when commands reach each device and tracks the device state between updates, producing full, timing-accurate histories of the modeled device parameters and outputs.
For example, a microwave synthesizer generates the oscillating signal used to drive transitions between internal ion levels, and a switch delivers that signal to the ion in pulses.
While the switch blocks the signal, the synthesizer itself continues to accumulate phase at its programmed frequency.
The frequency settings and their durations during this interval therefore affect the phase of the next pulse delivered to the ion.
The framework supplies these control histories, an apparatus description, and independent calibrations to reusable physical models that calculate the fields at the ions, ion dynamics, and measurement outcomes.

The detailed physical models also provide a reference for analyzing quantum computing protocols.
In a trapped-ion quantum processor, internal ion levels encode qubits and control pulses implement quantum logic gates.
For example, in gates mediated by shared vibrational motion, the qubit states and the ions' motion evolve together~\cite{Sutherland2022,Kirchhoff2024}.
Quantum error-correction circuits combine gates, measurements, and corrections determined by the measurement outcomes to protect a logical qubit encoded across several ions.
Simulations based on detailed physical models predict how imperfect operations and apparatus-specific noise affect the logical failure probability~\cite{Bermudez2017,Trout2018,Heussen2023,Grossman2026}.
For ion traps that distribute shared control waveforms among electrode zones, simulations also connect ion transport and gate schedules to logical error rates and cycle times~\cite{WISER2026}.

To show that the stack scales to more ions and longer experiments, we model a complete quantum error-correction round on a simulated calcium-ion platform and predict its logical failure probability.
We write an ARTIQ program for this round and run it in the ARTIQ simulator, and the resulting timeline sets the pulse and idle durations and the pulse frequencies and phases.
From this timeline, we calculate the joint internal and motional dynamics of individual gates.
After confirming negligible residual correlations at the gate endpoints, we trace out the motion and compose the resulting internal processes with measurement, reset, and wait steps into the complete correction round.
A further stochastic Pauli approximation represents errors relative to the intended gates as probabilistic mixtures of Pauli operations, enabling efficient simulation of Clifford circuits~\cite{Gidney2021}.
This approximation can change the predicted logical failure probability, with the size and sign of the change depending on the noise and correction protocol~\cite{Gutierrez2015,LeBlond2025,Plaquette2026}.
For the complete correction round, we quantify and bound the difference between the logical failure probabilities predicted by the composed processes and by the Pauli approximation.

In the following sections, we first describe the simulation framework and its physical inputs.
We then test the accuracy of its predictions against control hardware records and measurements on a single ytterbium ion.
Finally, we use a simulated calcium-ion platform to demonstrate how the physical models guide control improvement and provide a reference for quantum error-correction studies.

\section{Simulation framework}
\label{sec:method}

\begin{figure*}[tb]
\centering
\includegraphics[width=\textwidth]{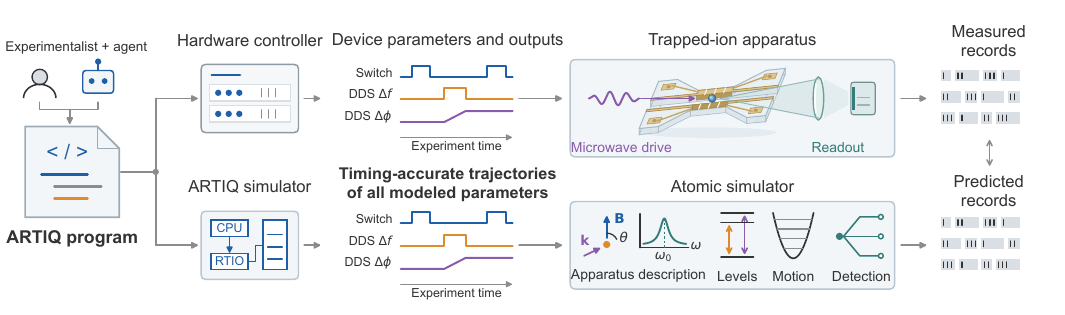}
\caption{Program-driven prediction of experimental responses. The same ARTIQ program runs on the hardware controller and its timing-accurate model. The device traces and measurement records in both rows are schematic. In this example, a direct digital synthesizer (DDS) continues to accumulate phase while a switch blocks the microwave signal from reaching the ion. A temporary frequency offset $\Delta f$ during this interval changes the phase of the next pulse by $\Delta\phi$ relative to a sequence at constant frequency. The simulator follows the parameters and outputs of every modeled control device on the same experimental timeline. The atomic simulator uses these outputs, an apparatus description, and independent calibrations to predict measurement records for comparison with experiment. Under characterized operating conditions, new programs can reuse the same apparatus inputs.}
\label{fig:concept}
\end{figure*}

Our simulation framework separates execution of the experimental program from calculation of the physical response, as shown in Fig.~\ref{fig:concept}.
The ARTIQ simulator executes the program to reconstruct the signals produced by the control hardware.
The atomic simulator uses these signals, an apparatus description, and independent calibrations as inputs to reusable physical models that calculate fields at the ions, ion dynamics, and measurement outcomes.
The apparatus description includes the atomic level structure, trap frequencies, magnetic fields, noise statistics, and calibrated relations between the control hardware's output signals and fields at the ions.
Under calibrated operating conditions, changing the program changes the simulated control history without requiring a new description of the apparatus physics.
For protocol calculations, the atomic simulator also accepts operation schedules directly and uses the same physical models without executing an ARTIQ program.
These schedules specify gates, measurements, waits, and conditional branches, with durations set by the controls and apparatus timings.

The ARTIQ simulator combines the Unicorn 2 processor emulator~\cite{Quynh2015Unicorn,Unicorn2} with models of the real-time input/output hardware and peripheral devices.
The processor emulator executes compiled experiment programs using the device configuration and settings supplied by the host computer.
The input/output hardware model determines which commands reach each device and when its registers are updated.
The peripheral models calculate device signals from these register updates.
Between register updates, each device model evolves the state needed to determine its later output.
Tracking these state changes, the simulator reconstructs the full parameter and output trajectories of every modeled device on a common experimental timeline.
We construct the input/output hardware and peripheral device models from the controller gateware, board behavior, and device specifications.

Experimentalists adapting the simulator to their apparatus can reuse the models for supported devices with their own configuration and apparatus calibrations.
They can check each relevant delay by measuring the time from a register update to the corresponding output change, then adjust the model if the measured and predicted delays differ.
A new device type requires the development of a corresponding model.

Trapped-ion simulators range from general tools~\cite{IonSimDocumentation,Li2022qutip,Rossignolo2026Atomic} to models for individual gates~\cite{Sutherland2022,Kirchhoff2024}. They evolve the ion state from a description of the pulse sequence and often invoke various approximations to limit the number of quantum mechanical states. Our atomic simulator takes as input the device outputs from the ARTIQ simulator plus calibration data obtained from ARTIQ experiments.

From these outputs and the apparatus description, the atomic simulator calculates the field envelopes and phases at the ions.
Field amplitudes, geometry, polarization, and atomic matrix elements determine the coupling strengths for the selected transitions.
The field phases set the phases of the coherent drive terms, and the level energies and drive frequencies determine the detunings from the modeled transitions.
These inputs define a Hamiltonian for the internal levels and motional states in the model, including both resonant and off-resonant couplings.
We also describe incoherent processes such as spontaneous decay with Lindblad operators.

For detailed dynamics, the numerical solvers propagate the joint internal and motional density matrix with these Hamiltonian and Lindblad terms.
We include noise by making the relevant Hamiltonian and Lindblad parameters depend on prescribed stochastic processes.
The noise model specifies how these processes couple to the levels and drives, together with their distributions and temporal correlations.
We propagate each sequence for the specified noise histories and average the resulting observables over the noise distribution.

For sequences with feedback, later ion dynamics depend on the ion state conditioned on each recorded measurement outcome.
The atomic simulator therefore calculates both the outcome probabilities and the corresponding postmeasurement states.
The detection model relates physical evolution during the measurement to the recorded signal, accounting for collection efficiency and background events in fluorescence detection.
Given the subsequent operations for each outcome, the atomic simulator propagates the corresponding conditional state and weights the predicted observables by that outcome's probability.

For long sequences, we use quantum processes to describe how individual operations transform the ion state, retaining the internal and motional degrees of freedom needed for the task.
These processes are derived from the same field and atomic models and can be composed independently when the omitted degrees of freedom carry negligible memory between operations.
For the seven-qubit Steane code~\cite{Steane1996} studied below, each gate calculation follows the joint internal and motional dynamics with an independently initialized thermal motional state whose mean occupation accounts for heating accumulated before that gate.
We trace out the motion after each gate and compose the resulting internal processes with measurement and wait operations. We test this approximation on selected gate and pulse sequences in Supplemental Material, Sec.~\ref{supp:ca_numerics}.
The round calculation therefore includes motional effects in each gate without explicitly propagating the motional state.

For Clifford sequences, an additional Pauli approximation replaces the error relative to each intended gate with a probabilistic mixture of Pauli operations, enabling efficient stabilizer simulation~\cite{Gidney2021}.
This further reduction discards interference between distinct Pauli errors.
For the correction round below, we bound the change in logical failure probability introduced by this additional approximation.

We deploy large-language-model agents that use the framework to construct the experimental programs and simulation studies reported here.
The experimental programs specify the control sequences, while the simulations reuse device and atomic models with inputs for the relevant apparatus.
The agents examine simulated device signals and ion dynamics to diagnose unexpected behavior and adjust control parameters accordingly.
Because the simulation stack runs without the experimental apparatus, multiple agents develop experiments and verify protocols in parallel before running them on hardware.

\section{Experimental validation}
\label{sec:validation}

We test how the simulation stack described in Sec.~\ref{sec:method} predicts ion responses from control programs and apparatus inputs.
We compare predicted control outputs with hardware records and predicted ion responses with measurements on a single $^{171}$Yb$^{+}$ ion in a monolithic fused silica trap~\cite{Menon2026}.
For each run, we use independent calibrations and the model assumptions in the Supplemental Material without fitting inputs to the target measurements.

The $S_{1/2}$ ground manifold consists of $|F,m_F\rangle=|0,0\rangle$ and the three $F=1$ states, where $F$ is the total angular momentum and $m_F$ its projection along the magnetic field.
Microwaves couple $|0,0\rangle$ to $|1,0\rangle$ on the $\pi$ transition and to $|1,\pm1\rangle$ on the $\sigma^\pm$ transitions.
The coherent experiments begin with optical pumping into $|0,0\rangle$ and end with fluorescence detection, for which $F=1$ and $F=0$ are nominally bright and dark, respectively, as distinguished by a photon number threshold~\cite{Olmschenk2007}.
We calculate the microwave response with a common model of all four ground states and their off-resonant couplings.

\subsection{Control history and Ramsey phase}

We first test the phase history passed from the device model to the atomic calculation using two $\pi/2$ pulses on the $\pi$ transition.
While the microwave output is off between pulses, we change the frequency of the drive synthesizer, reset its phase, or do both.
Frequency changes alter the phase accumulated before the second pulse, while a reset establishes a new phase origin.
For the two Ramsey programs tested, the calculated commands and relative event times match the controller records.
The phase changes measured in the downconverted microwave signal also agree with the predictions, as detailed in Appendix~\ref{app:yb_control}.

\begin{figure*}[tb]
\centering
\includegraphics[width=\textwidth]{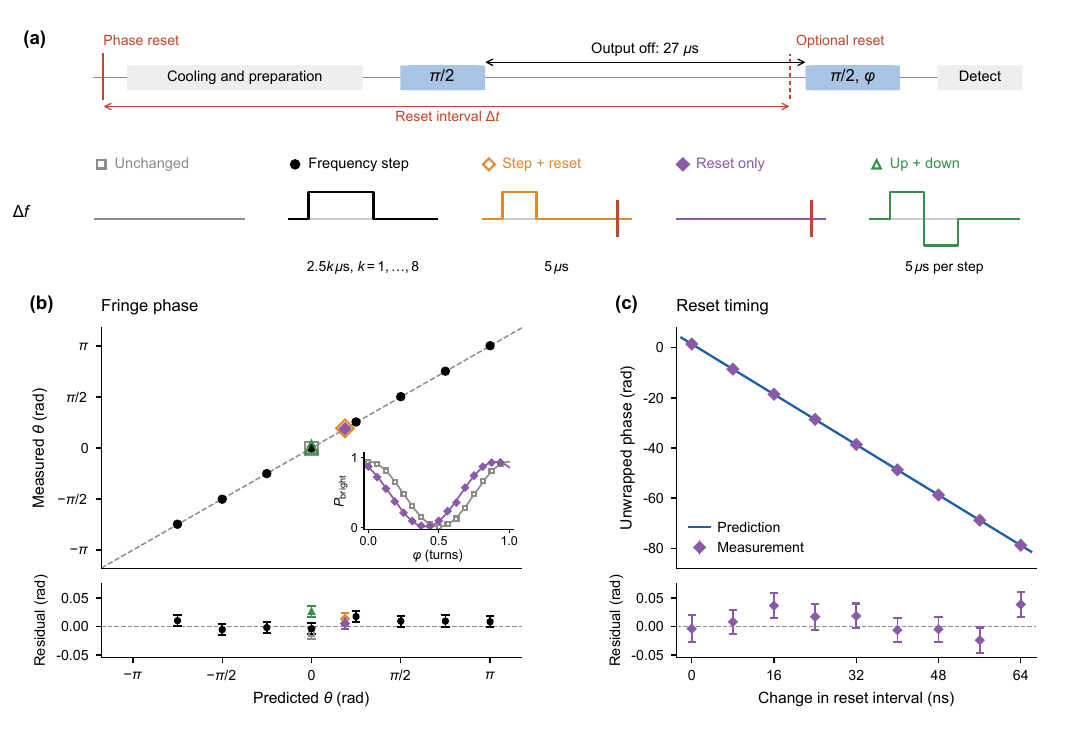}
\caption{Ramsey phase predicted from controller history. (a) Two microwave $\pi/2$ pulses on the $\pi$ transition interrogate a $^{171}$Yb$^+$ ion prepared in $|0,0\rangle$. Frequency steps of $\pm50$~kHz and an optional phase reset change the synthesizer history while the microwave output is off for 27~$\mu$s. This history sets the phase of the second pulse relative to the first. (b) Predicted and measured fringe phases $\theta$ agree across twelve control histories. The inset illustrates the fringe displacement caused by a reset, with the final pulse phase $\varphi$ scanned in turns. (c) Moving the second reset in 8~ns steps gives a measured unwrapped phase slope of $-1.2568\pm0.0004$~rad/ns, compared with $-1.25669$~rad/ns predicted, with unwrapping guided by the programmed frequency. The simulator reproduces the measured Ramsey phases across changes in synthesizer history and reset timing. Lower plots give measured minus predicted phases. Error bars show standard errors.}
\label{fig:paths}
\end{figure*}

To measure the corresponding phase shift at the ion, we scan the programmed phase of the second pulse and record the bright probability.
We compare the phase of the resulting Ramsey fringe with that of a reference sequence with unchanged synthesizer settings.
The measured fringe shifts agree with the predictions across the twelve control histories in Fig.~\ref{fig:paths}(b).
We vary the interval from an initial reset before preparation to a second reset between the pulses in steps of one 8~ns controller clock cycle.
After unwrapping the fringe phases using the programmed synthesizer frequency, the measured slope versus reset interval is $-1.2568\pm0.0004$~rad/ns, compared with $-1.25669$~rad/ns predicted.
This agreement indicates that the simulator captures how controller timing changes the microwave phase at the ion.

\subsection{Phase shifts from off-resonant couplings}

We next test the phase shifts predicted by the same physical models when several off-resonant transitions contribute.
Between the Ramsey pulses, we apply one to four additional microwave pulses at a frequency 1~MHz above or below the $\sigma^+$ transition frequency.
We measure the fringe shift relative to a sequence without these dressing pulses.
For the same calibrated coupling at both frequencies, a model restricted to the nearest $\sigma^+$ transition predicts equal and opposite second-order shifts.
The measured shifts are instead positive at both detunings for all four pulse numbers, as predicted by the full multilevel calculation.

\begin{figure}[tb]
\centering
\includegraphics[width=\columnwidth]{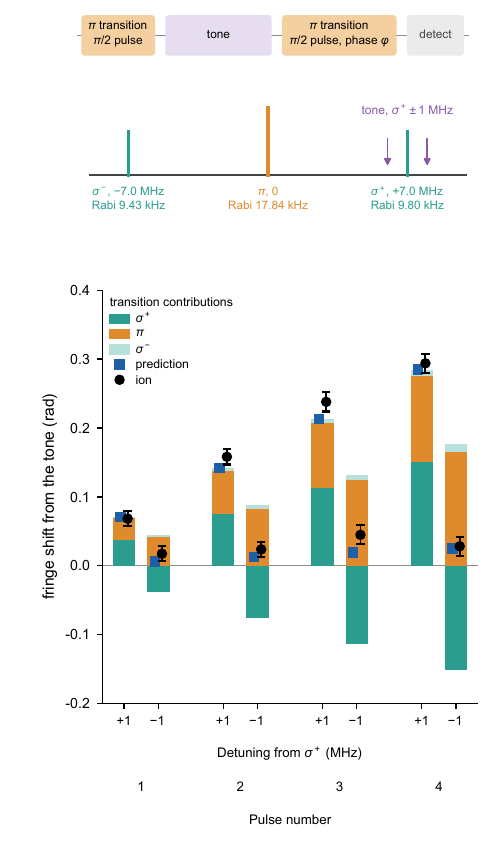}
\caption{Measured light shifts follow the combined multilevel response. An ion prepared in $|0,0\rangle$ receives two $\pi/2$ pulses on the $\pi$ transition enclosing one to four 250~$\mu$s microwave dressing pulses at a frequency 1~MHz above or below the $\sigma^+$ transition frequency. Fringe shifts are relative to a sequence without dressing. A two-level description of $\sigma^+$ alone gives the dark teal second-order contribution. Adding the positive and negative contributions from all three transitions shown by the bars gives a positive net shift at both detunings, because the additional $\pi$ contribution outweighs the negative $\sigma^+$ contribution below resonance. The measurements follow this combined response and agree with the full multilevel predictions shown by blue squares, supporting the simulator's calculation of the light shift from the simultaneous off-resonant couplings. Error bars show standard errors.}
\label{fig:blind}
\end{figure}

The $\pi$ transition lies about 7~MHz below $\sigma^+$, placing both dressing frequencies above it.
Its positive contribution is large enough to reverse the negative shift predicted below the $\sigma^+$ resonance, as shown in Fig.~\ref{fig:blind}.
The still more distant $\sigma^-$ transition adds a smaller positive contribution at both frequencies.
The nearest-transition approximation predicts a zero sum of the shifts at the two detunings, so we use this sum to test the multilevel prediction.
For four dressing pulses, this sum is $0.322\pm0.019$~rad measured and 0.310~rad predicted.
The agreement supports the multilevel prediction as a reference for assessing the nearest-transition approximation.

\subsection{Coherent rotations and effective pulse area}

\begin{figure*}[tb]
\centering
\includegraphics[width=\textwidth]{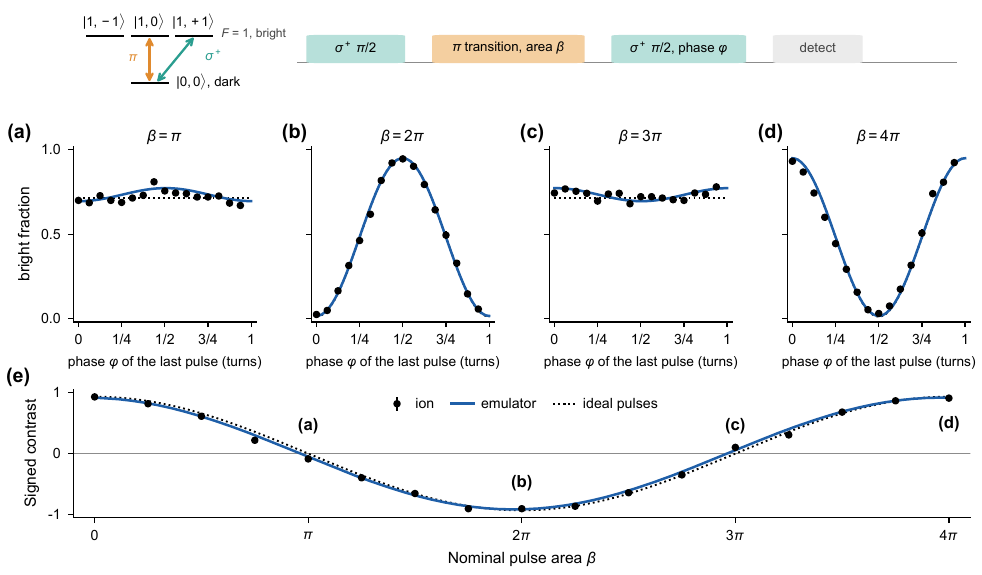}
\caption{Measured fringes reveal relative amplitude signs and pulse area errors. Two $\sigma^+$ $\pi/2$ pulses enclose a $\pi$ transition pulse of nominal area $\beta$. For an ion initially in $|0,0\rangle$, the final $\sigma^+$ pulse recombines the amplitude remaining in that state with a reference amplitude in $|1,+1\rangle$. (a)--(d) Bright probability $P$ versus final pulse phase $\varphi$ in turns for $\beta=\pi,2\pi,3\pi,4\pi$. Ideal rotations through $\pi$ and $3\pi$ leave no amplitude in $|0,0\rangle$ to interfere with the reference, giving flat fringes. The program applies the duration correction measured with pulses shortly after optical pumping to the central pulse at a much longer delay, producing the observed residual fringes. At $\pi$, the measured fringe has a fitted amplitude of $0.037\pm0.007$ and the prediction is $0.039\pm0.003$. At $3\pi$, they are $0.025\pm0.007$ and $0.038\pm0.006$. (e) Signed contrast $P(0)-P(1/2)$ over the pulse area scan. A $2\pi$ rotation reverses the returning amplitude relative to the reference, giving negative contrast, while $4\pi$ restores its sign and positive contrast. The coherent model reproduces both the inversion and the small residual oscillations caused by pulse area errors. Experimental error bars and measured amplitude uncertainties are standard errors. Shading and predicted amplitude ranges reflect calibration uncertainty and noise sensitivity around the noiseless predictions, as defined in Supplemental Material, Sec.~\ref{supp:yb_inputs}.}
\label{fig:physics}
\end{figure*}

An ideal $2\pi$ rotation on the $\pi$ transition reverses the amplitude in $|0,0\rangle$ relative to an undriven reference state.
We test the simulator's prediction of this coherent response by placing the rotation between two $\sigma^+$ $\pi/2$ pulses.
The first $\sigma^+$ pulse creates a reference amplitude in $|1,+1\rangle$, and the second recombines it with the amplitude remaining in $|0,0\rangle$.
The measured fringes obtained by scanning the final pulse phase invert after a $2\pi$ rotation and return after $4\pi$, as predicted in Fig.~\ref{fig:physics}.

For an ideal central rotation through $\pi$ or $3\pi$, no amplitude remains in $|0,0\rangle$ to interfere with the reference, so the fringe vanishes.
The measured fringes show small oscillations at nominal areas \(\pi\) and \(3\pi\) because the control program uses an incomplete calibration.
The Rabi calibration experiment occurs directly after optical pumping.
Based on experimental data, the large-language-model agent observes an effective 1.6~\(\mu\)s delay before the microwave tone is applied to the ion.
The agent then adds this time to all microwave pulses.

This represents a mismatch between the experimental apparatus and the state of the control hardware.
We expect this is due to residual laser light from the optical pumping shifting the microwave tone out of resonance.
For this experiment, the agent unnecessarily increases the duration of the \(\pi\) pulse that occurs significantly after optical pumping.
This results in an angle of \(\pi+0.16\) radians and allows us to predict the observed small fringe amplitudes: \(0.0386\pm0.0026\) at \(\pi\) and \(0.0385\pm0.0056\) at \(3\pi\), compared with measured values of \(0.0369\pm0.0070\) and \(0.0254\pm0.0070\), respectively.

\subsection{Predicting photon counts with feedback}

In the preceding experiments, photon counts from fluorescence collection are the final readout.
We now test whether the framework predicts both the probability of a detection outcome and the photon counts after a pulse conditioned on that outcome.
During detection, off-resonant scattering can pump the ion from the bright $F=1$ manifold into the dark $F=0$ state, reducing fluorescence.
Finite collection efficiency also allows low counts from ions that remain bright.
We prepare $|1,0\rangle$, record a first photon count $k_1$, apply a $\pi$ pulse on the $\pi$ transition only when $k_1\leq1$, and record a second count $k_2$.
The windows have equal duration within each run, either 100~$\mu$s or 1~ms.

The measured low-count branch probability is about 75\% in the 100~$\mu$s run and 5\% in the 1~ms run.
Within that branch, the probability of a bright second result with $k_2\geq2$ instead rises from about 18\% to 97\%.
To predict these probabilities, the atomic simulator propagates the count-conditioned states through the subsequent operations.
The measurement model in Appendix~\ref{app:yb_detection} reproduces both changes, as shown in Table~\ref{tab:yb_feedback}.
The calculated states conditioned on low counts differ between the two runs.
After 100~$\mu$s, low counts usually select ions still in $F=1$, and the conditional pulse transfers only the $m_F=0$ component into the dark state.
After 1~ms, the selected ions are mainly in $F=0$, and the pulse returns them to the bright manifold.

The agreement across the coherent and feedback experiments supports the simulation stack's predictions of ion responses and measurement statistics from control programs and apparatus inputs.

\begin{table}[tb]
\caption{Predicting photon-count statistics with feedback. An ion prepared in $|1,0\rangle$ receives a $\pi$ pulse on the $\pi$ transition between two detection windows of equal duration if the first count satisfies $k_1\leq1$. A bright second result satisfies $k_2\geq2$. Between the 100~$\mu$s and 1~ms runs, the low-count branch becomes less likely while its conditional bright probability increases. In the model, low counts mainly select ions still bright in the 100~$\mu$s run but ions pumped dark by detection light in the 1~ms run, and the feedback pulse returns the latter to the bright manifold. Propagating these conditional states through the feedback pulse and second detection reproduces both measured changes. Measured uncertainties are standard errors. Predicted uncertainties reflect the detection intensity calibration.}
\label{tab:yb_feedback}
\centering
\begin{tabular*}{\columnwidth}{@{\extracolsep{\fill}}lcc@{}}
\toprule
\makebox[0.18\columnwidth][l]{Duration} & \makebox[0.37\columnwidth]{Measured} & \makebox[0.37\columnwidth]{Predicted} \\
\midrule
\multicolumn{3}{c}{Low-count branch, $\Pr(k_1\leq1)$} \\
100~$\mu$s & $0.749\pm0.003$ & $0.747\pm0.027$ \\
1~ms & $0.0485\pm0.0048$ & $0.0486\pm0.0013$ \\
\midrule
\multicolumn{3}{c}{Conditional bright result, $\Pr(k_2\geq2\mid k_1\leq1)$} \\
100~$\mu$s & $0.178\pm0.003$ & $0.180\pm0.018$ \\
1~ms & $0.969\pm0.018$ & $0.9494\pm0.0005$ \\
\bottomrule
\end{tabular*}
\end{table}

\begin{figure*}[tb]
\centering
\includegraphics[width=\textwidth]{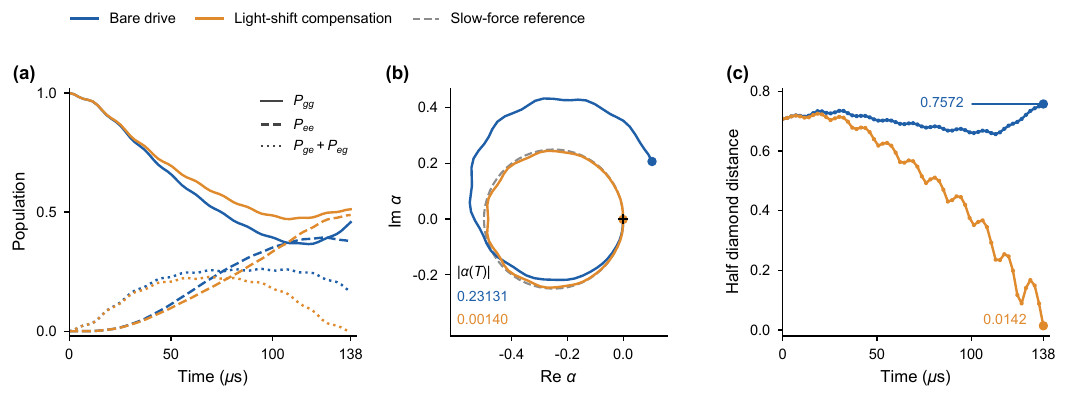}
\caption{Light-shift compensation improves motional closure and reduces the channel error of a M\o lmer--S\o rensen (MS) gate. The simulated $^{40}$Ca$^+$ pair has optical qubit states $g$ and $e$ in the $S_{1/2}$ and $D_{5/2}$ manifolds and thermal mean occupation $\bar n=0.05$. The calculation includes spontaneous decay but no laser or magnetic noise, mode frequency fluctuations, or motional heating. (a) Starting from $|gg\rangle$, the compensated drive reaches nearly equal $|gg\rangle$ and $|ee\rangle$ populations at the gate endpoint. Without compensation, 0.165 of the population remains in $|ge\rangle$ and $|eg\rangle$. (b) For the same initial state, the displacement $\alpha$ tracks motion correlated with the collective spin. At $T=138.333$~$\mu$s, marked by circles, compensation reduces the residual displacement magnitude from 0.231 to 0.0014. The slow-force reference shows the trajectory from only the near-resonant spin-dependent force, as defined in Appendix~\ref{app:ca_processes}. (c) Half diamond distance $D(t)=\tfrac12\|\mathcal E(t)-\mathcal U_{\mathrm{target}}\|_\diamond$ from the reduced internal process to the same fixed final target gate for both drives. At the gate endpoint, compensation reduces this distance from 0.757 to 0.0142.}
\label{fig:gate}
\end{figure*}

\begin{figure*}[!t]
\centering
\includegraphics[width=\textwidth]{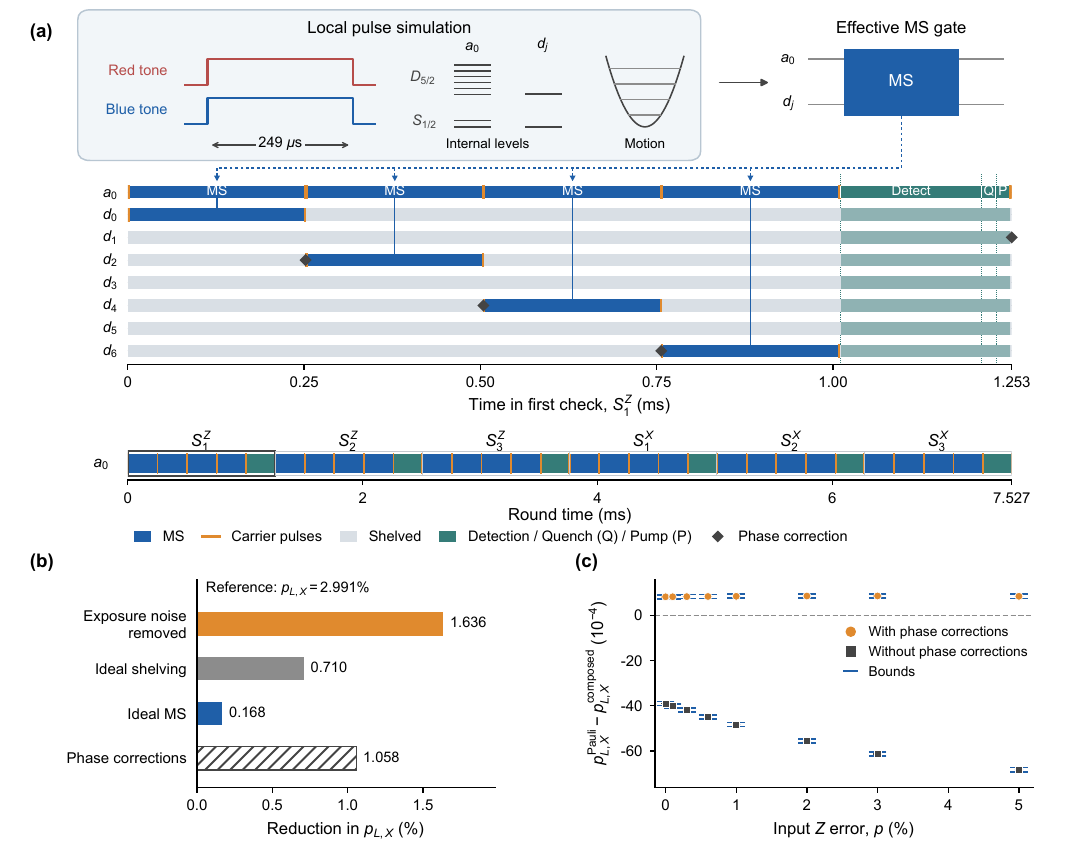}
\caption{Logical predictions from individual gate dynamics in a simulated Steane correction round. Seven data ions start in $|+_L\rangle$ with independent initial $Z$ errors of probability $p$. The logical failure probability $p_{L,X}$ is the probability of wrong logical $X$ parity after minimum-weight decoding, ideal terminal $X$ readout and residual syndrome correction, without postselection.
(a) Tracing out motion from local multilevel MS simulations yields effective internal processes for the 7.527~ms correction schedule. Detection and reset light also act on the shelved data ions. Short pulse marks are widened for visibility.
(b) Absolute reduction in $p_{L,X}$ from the common 2.9910\% reference at $p=0$. The three filled bars use the same schedule and compensation. Exposure noise removal eliminates the separate channels for laser and magnetic dephasing over scheduled intervals and for decay not already included in gate or light processes. The other comparisons idealize complete shelving on the data and ancilla ions or the MS processes, with exposure noise unchanged. Exposure removal and shelving idealization both give larger reductions than MS idealization. The hatched bar is the reduction provided by the phase corrections, obtained by comparing the reference with the same program without them, for which $p_{L,X}=4.0488\%$.
(c) Pauli approximation error $\Delta p_{L,X}=p_{L,X}^{\mathrm{Pauli}}-p_{L,X}^{\mathrm{composed}}$ relative to composed local processes with coherent errors, for the reference program and for the same program without phase corrections. For the reference program the Pauli prediction overestimates the logical failure probability by about $8\times10^{-4}$ across the range of input error probability. Without phase corrections it underestimates the logical failure probability, by $3.9\times10^{-3}$ at $p=0$ and $6.8\times10^{-3}$ at $p=0.05$. Orange circles and gray squares show the difference between the full Pauli and composed calculations for the two programs, with error bars from discarding Pauli paths whose total weight is below $10^{-5}$. Blue intervals are bounds on the same difference derived in Appendix~\ref{app:ca_bound}, which do not rely on the full composed calculation.}
\label{fig:round}
\end{figure*}

\section{Gate dynamics and logical error propagation on a virtual Ca$^{+}$ processor}

Having tested the stack on one ion in Sec.~\ref{sec:validation}, we now show that it scales in both ion number and sequence length using a virtual apparatus.
To demonstrate this, we simulate a $^{40}$Ca$^{+}$ ion chain and its control hardware, encoding optical qubits in the Zeeman states $g=|S_{1/2},m_J=-1/2\rangle$ and $e=|D_{5/2},m_J=-5/2\rangle$.
For this apparatus, we choose to implement the seven-qubit Steane code~\cite{Steane1996}, using seven data ions and one ancilla.
For this code, we write an ARTIQ program to execute one quantum error correction round consisting of six stabilizer measurements, each comprising four M\o lmer--S\o rensen (MS) gates~\cite{SorensenMolmer2000}, single-ion rotations, detection, and reset.
The ARTIQ simulator executes the compiled program to reconstruct each device's output timeline, and the atomic simulator predicts logical failure probability from these outputs.
Pulse and idle durations set decoherence and heating, while frequencies and phases set coherent gate errors.

The joint state space of eight multilevel ions and their motion grows exponentially with ion number, making direct state evolution infeasible.
So we simulate each gate separately, evolving the internal states of its addressed ions together with their motion.
Once we confirm negligible residual correlations between the internal states and motion at each gate endpoint, we trace out motion and compose the internal processes according to the program timeline.
For efficiency, we then replace errors relative to intended gates with stochastic Pauli errors.
Circuit-level simulations commonly take the probabilities of these Pauli errors as inputs, for example from hardware characterization~\cite{Brown2023Quantinuum,Dalvi2022DPS}.
Here they are outputs of the detailed model, calculated from the apparatus description and program without separately assigned error parameters.
We can therefore trace each contribution to the logical failure probability to a physical cause and quantify how much the Pauli approximation itself changes that probability.
In what follows, we first illustrate detailed dynamics with a two-ion MS gate, then compare physical error contributions within the round and assess the Pauli approximation.

\subsection{Multilevel dynamics of an entangling gate}

We first diagnose and compensate a systematic error in a two-ion MS gate driven bichromatically near motional sidebands~\cite{SorensenMolmer2000}.
The calculation includes off-resonant couplings to the carrier and other Zeeman transitions, light shifts from far-detuned dipole coupling to the $P_{1/2}$ and $P_{3/2}$ levels, initial thermal motion, and spontaneous decay. To focus the diagnosis on coherent drive errors, we omit laser intensity and phase noise, magnetic field and mode frequency fluctuations, and motional heating during the gate.

The bichromatic drive produces a spin-dependent force that ideally returns the motion to its initial state while entangling the spins.
Without compensation, off-resonant light shifts leave a residual motional displacement at the gate endpoint.
A language model agent identified these shifts from the simulated dynamics and compensated them by shifting both drive frequencies equally.

Starting from $|gg\rangle$ and thermal motion with mean occupation $\bar n=0.05$, the compensated drive reaches $|gg\rangle$ and $|ee\rangle$ populations of 0.512 and 0.488 at 138.3~$\mu$s [Fig.~\ref{fig:gate}(a)].
Without compensation these populations are 0.458 and 0.377, and the remaining 0.165 is left in $|ge\rangle$ and $|eg\rangle$.
Light-shift compensation improves the closure of the spin-conditioned motional trajectory, reducing the residual displacement $|\alpha(T)|$ from 0.231 to 0.0014 [Fig.~\ref{fig:gate}(b)].
It also brings the internal operation closer to the target entangling gate, with the endpoint half diamond distance falling from 0.757 to 0.0142 [Fig.~\ref{fig:gate}(c)].
These results show how the detailed dynamics guide the correction of coherent gate errors.

\subsection{Physical errors in a correction round}

We now compare the logical effects of coherent operation errors, decoherence, and motional heating in a complete correction round. Spontaneous decay, laser phase diffusion, and magnetic dephasing are modeled, while laser intensity and mode frequency fluctuations are omitted.
Separate channels apply laser and magnetic dephasing over the scheduled intervals, including the MS pulses, and add spontaneous decay where it is not already included in a gate or light process.
We refer to this set of decoherence channels as exposure noise.

Trapped-ion experiments have demonstrated fault-tolerant error correction with the seven-qubit Steane code~\cite{RyanAnderson2021,Postler2024}.
Our simulated round uses seven data ions ideally encoded in $|+_L\rangle$ and one ancilla reused for three $Z$ and three $X$ checks.
Each check combines four 249~$\mu$s MS interactions, carrier rotations, ancilla detection, and reset.
We protect the data ions during operations on other ions by spectroscopic decoupling~\cite{Parrado2021}, shelving them in two $D_{5/2}$ states and restoring them for later gates.
The pulses that hide and restore the data also drive other Zeeman transitions off resonance, introducing population transfer and coherent errors.
The models also account for global detection and reset light acting on the shelved data ions.
The shelving pulses and the detection and reset light each leave a deterministic phase shift on the data ions, which we compensate by updating the control phases when each ion is restored.
The phase corrections are fixed before the round comparisons.
The full schedule in Fig.~\ref{fig:round}(a) lasts 7.527~ms.

We calculate this round by composing effective processes for its gates, measurements, and intervening intervals.
The MS processes follow from the same atomic and field models at the eight-ion working point in Appendix~\ref{app:ca_processes}, with an independent thermal motional state for each gate.
We trace out motion at each gate endpoint and apply the resulting internal processes at the scheduled locations in Fig.~\ref{fig:round}(a).

We propagate the conditional ion states through these processes for all 64 syndrome outcomes.
For each outcome, a minimum-weight decoder sets the Pauli correction frame.
We apply this frame to the bits from an ideal transversal $X$ readout, then use the syndrome inferred from those bits to correct residual errors.
For the chosen noise parameters of the simulated calcium apparatus, the predicted probability of wrong logical $X$ parity is $p_{L,X}=2.9910\%$.

We compare the effects of exposure noise and imperfect operations by removing selected noise channels or replacing selected operations with ideal processes.
These comparisons keep operation times, decoding, and compensation fixed.
In Fig.~\ref{fig:round}(b), removing the exposure channels lowers $p_{L,X}$ to 1.3555\%.
Idealizing the complete shelving processes on the data and ancilla ions gives 2.2815\%, compared with 2.8225\% when only the MS processes are idealized.
Both comparisons apply the exposure channels over the same durations.
At this working point, exposure noise and shelving errors dominate the logical failure probability over MS gate infidelities.
We also evaluate the same program without the phase corrections that compensate the shelving and light-induced phase shifts.
Its logical failure probability is 4.0488\%, so the phase corrections lower $p_{L,X}$ by 1.058 percentage points [hatched bar in Fig.~\ref{fig:round}(b)].

\subsection{Effect of the Pauli approximation}

We next quantify how a stochastic Pauli approximation changes the logical failure probability predicted by the composed processes.
This representation uses Pauli mixtures for errors relative to the intended Clifford gates and population transition maps for detection and reset.
Because coherent errors from different operations add in amplitude while the Pauli approximation adds only their probabilities, the difference between the two predictions depends on the relative signs of these errors.
To test how the difference depends on the state entering the round, we apply independent $Z$ errors of probability $p$ to each data ion before the round, keeping the apparatus noise and decoder fixed.

In Fig.~\ref{fig:round}(c), the Pauli prediction for the reference program exceeds the composed result across the full range of $p$, by about $8.2\times10^{-4}$ at $p=0$ and $8.4\times10^{-4}$ at $p=0.05$.
This offset arises from coherent residuals of the shelving and restoration pulses that the phase corrections do not cancel.
The composed calculation includes the interference between these residuals, and the Pauli approximation discards it.
The blue intervals bound this difference without taking the directly calculated composed probability as an input, and all of them exclude zero.
We compare the Pauli prediction with a hybrid calculation that uses composed maps for all gates and sequences containing shelving operations, and Pauli maps for the remaining operations.
Bounds on the remaining process replacements then give the intervals derived in Appendix~\ref{app:ca_bound}.

The Pauli approximation error depends on the coherent phases that the control program leaves on the data ions.
Without the phase corrections, the composed logical failure probability at $p=0$ rises from 2.9910\% to 4.0488\%, while the Pauli prediction rises from 3.0730\% to 3.6591\%.
The Pauli prediction then falls below the composed result, by $3.9\times10^{-3}$ at $p=0$ and $6.8\times10^{-3}$ at $p=0.05$ [gray squares in Fig.~\ref{fig:round}(c)].
The bounds again exclude zero at all values of $p$.
At $p=0$ the Pauli approximation therefore accounts for only 55\% of the reduction in $p_{L,X}$ that the phase corrections provide.
The uncorrected phases all have the same sign, so their amplitudes add constructively within an ion and between ions, and the Pauli approximation underestimates the logical failure probability.

By composing processes derived from individual pulse dynamics, we evaluate the logical consequences of physical errors without propagating motion through the full correction round.
With the schedule fixed, the composed processes provide a common reference for comparing physical errors and for bounding the effect of the additional Pauli approximation on logical failure probability.
The composed and Pauli calculations treat motion identically, so the differences in Fig.~\ref{fig:round}(c) isolate the effect of the Pauli approximation.
They do not include the error from resetting motion between gates, which is examined in Supplemental Material, Sec.~\ref{supp:ca_numerics}.

\section{Conclusion}

We reconstruct timing-accurate control histories from compiled ARTIQ programs and supply them, with apparatus descriptions and independent calibrations, to reusable physical models that predict fields, ion dynamics, and measurement outcomes.
By tracking device state between commands, the device models capture how earlier updates affect later outputs.
Researchers can inspect the control signals and ion dynamics to diagnose unexpected responses and evaluate changes to the program.
By deploying large-language-model agents on the simulation stack, we demonstrate a workflow for parallel experimental development and protocol verification without the experimental apparatus.

The simulation stack executes the same compiled program as the apparatus, so predictions and measurements concern the same experiment.
With no manual rewrite between them, we test the device and atomic models directly against the measured signals.
In simulation, we can also change an experiment in ways no apparatus permits, such as switching off spontaneous decay.
For the simulated correction round in Fig.~\ref{fig:round}(b), we removed exposure noise, idealized shelving and idealized MS gates individually, with exposure noise removal giving the largest reduction.
Removing the phase corrections from the control program raised the logical failure probability by 1.06 percentage points, of which a Pauli approximation reproduced only 55\%.
We expect to compare noise reductions and shorter schedules in simulation, reserving apparatus time for testing predictions.
The next tests extend those made for one ion to multi-ion gates and a complete correction round, with the same program running in both places.

In our previous work, language model agents operated a trapped-ion apparatus through a control interface whose execution gate decides whether a program is safe to run on the hardware, but cannot determine whether it is physically correct, will produce the intended outcome or make judgements on when to change the experimental approach~\cite{Wang2026SafetyGated}.
Connecting our simulation stack to this interface lets us evaluate a proposed experiment by its predicted effect on the ions before it runs.
Studying and improving a model's judgement on when to change the experimental approach requires many complete experimental runs, which the simulation stack can run in parallel, safely and reproducibly.
Our simulation stack achieves a key step towards fully autonomous experimentation in trapped-ion quantum computing that progresses from safe execution through prediction of results, to deciding what to measure next on the apparatus.

\begin{acknowledgments}
This work was supported by the Army Research Office (W911NF-26-1-A063), the National Science Foundation QuSeC-TAQS program (2326810), the National Science Foundation NQVL project QACTI (2531350), and the National Science Foundation STAQ project (PHY-2325080).
\end{acknowledgments}

\data{The data supporting the findings of this study are available from the corresponding authors upon reasonable request. The code for the simulation stack described in this study is publicly available at \url{https://gitlab.oit.duke.edu/dw346/trapped-ion-simulation-stack}.}

\appendix
\section{Control phase and calibration}
\label{app:yb_control}

The microwave drive is produced by mixing a direct digital synthesizer signal near 200~MHz with a local oscillator near 12.44~GHz to reach the 12.64~GHz ground-state splitting.
The sources share a frequency reference, and the sum frequency output transfers synthesizer phase changes to the microwave field.
In the Ramsey sequence, a frequency offset $\Delta f$ held for a time $t_h$ while the microwave output is off adds a phase $2\pi\Delta f t_h$ before the second pulse.
For the reset-only program at constant synthesizer frequency $f_{\mathrm{s}}$, the second reset changes the relative pulse phase by $-2\pi f_{\mathrm{s}}\Delta t$ modulo $2\pi$, where $\Delta t$ is the interval from the initial reset before state preparation to the second reset.

The calculated commands and relative event times match the hardware analyzer records in all 256 trial windows from the two tested Ramsey programs.
Relative to the unchanged setting, the phase changes measured in the downconverted microwave signal differ from predictions based on the synthesizer commands by at most 9.4~mrad.

Rabi and delay scans determine an effective turn-on delay that depends on the experimental context, including the delay between optical pumping and the pulse.
The effective turn-on delay is defined as the missing rotation angle divided by the calibrated angular Rabi frequency.
We use the values at the corresponding pulse delays when calculating the microwave response.
Magnetic noise is represented by a Gaussian field offset that is constant within each trial, with its width calibrated by Ramsey measurements.
The experiment-specific inputs and data analysis are given in Supplemental Material, Sec.~\ref{supp:yb_inputs}.

\section{Photon-count measurement and feedback}
\label{app:yb_detection}

Light near 369~nm drives $S_{1/2}(F=1)$ to $P_{1/2}(F=0)$, while off-resonant excitation through $P_{1/2}(F=1)$ permits decay into the dark $S_{1/2}(F=0)$ state.
Light near 935~nm returns population from $D_{3/2}$ to the fluorescence cycle through the $[3/2]_{1/2}$ manifold.
An independent measurement of optical repumping out of the dark ground state sets the detection intensity for each run.
The optical Bloch model includes these channels together with photon collection efficiency and background counts.
The inputs for the two feedback runs are listed in Supplemental Material, Table~\ref{tab:yb_detection_inputs}.

We group recorded counts into zero, one, and at least two photons.
For each group $g$, the optical Bloch evolution defines a measurement map $\mathcal M_g$ on the initial ion state $\rho$.
The outcome probability $p_g$ and normalized conditional state $\rho_g$ are
\begin{equation}
 p_g=\operatorname{Tr}\mathcal M_g(\rho),\qquad
 \rho_g=\frac{\mathcal M_g(\rho)}{p_g},\qquad p_g>0.
\end{equation}

We calculate these maps using the quantum jump description of photon counting~\cite{Zoller1987Jumps}.
For each count group, an unnormalized state $\tilde{\rho}_g$ evolves under the unconditional optical Bloch generator $\mathcal L$ and the recorded count map $\mathcal J$ according to
\begin{equation}
\begin{aligned}
\mathcal J\rho&=\eta\!\sum_{\mu\in369\,\mathrm{nm}} C_\mu\rho C_\mu^\dagger+b\rho,\\
\dot{\tilde{\rho}}_0&=(\mathcal L-\mathcal J)\tilde{\rho}_0,\\
\dot{\tilde{\rho}}_1&=(\mathcal L-\mathcal J)\tilde{\rho}_1+\mathcal J\tilde{\rho}_0,\\
\dot{\tilde{\rho}}_{\geq2}&=\mathcal L\tilde{\rho}_{\geq2}+\mathcal J\tilde{\rho}_1.
\end{aligned}
\end{equation}
Here $C_\mu$ are spontaneous emission operators, $\eta$ is the collection efficiency, and $b$ is the Poisson background count rate.
Initially $\tilde{\rho}_0=\rho$ and the other groups have zero weight.
For a detection window of duration $T$, the resulting map is $\mathcal M_g(\rho)=\tilde{\rho}_g(T)$.
Unobserved emissions remain in $\mathcal L$, while a background count changes the recorded group without changing the ion state.

For each noise realization, we propagate the initial $|1,0\rangle$ state through the first detection window.
We apply the calibrated microwave pulse on branches with $k_1\leq1$ and propagate all count groups through the second detection window, treating the intervening light-off gaps as identity evolution.
We average the resulting joint count distribution over the noise before conditioning on $k_1\leq1$.
This ordering accounts for the change in noise weights caused by selecting the low-count branch.

\section{Calcium models and logical readout}
\label{app:ca_processes}

\subsection{Apparatus and working points}

The simulated calcium apparatus has a magnetic field of 0.52~mT along the chain axis.
The 729~nm field couples the optical qubit states $|S_{1/2},-1/2\rangle$ and $|D_{5/2},-5/2\rangle$.
Addressed beams propagate at 45 degrees to the chain and are linearly polarized perpendicular to the plane containing the propagation and quantization axes.
Hiding transfers the $S_{1/2}$ component to $|D_{5/2},-3/2\rangle$, storing the qubit in two $D_{5/2}$ states until restoration.
Table~\ref{tab:ca_gates} distinguishes the two-ion mechanism example from the eight-ion correction round.

\begin{table}[tb]
\caption{Nominal MS working points for the two calcium calculations. The per-tone Rabi frequency is the carrier coupling before the Lamb--Dicke factor. Both calculations start with thermal mean occupation 0.05 in the axial center-of-mass mode.}
\label{tab:ca_gates}
\centering
\begin{tabular}{lcc}
\toprule
Quantity & Two ions & Eight ions \\
\midrule
Mode frequency, MHz & 0.90 & 0.50 \\
Lamb--Dicke parameter & 0.05107 & 0.03426 \\
Sideband detuning, kHz & 7.2289 & 4.0161 \\
Rabi frequency, kHz & 70.7693 & 58.6092 \\
Gate duration, $\mu$s & 138.333 & 249 \\
\bottomrule
\end{tabular}
\end{table}

\subsection{Two-ion gate dynamics}

The two-ion calculation includes both $S_{1/2}$ levels and the three $D_{5/2}$ levels with $m_J=-5/2,-3/2,-1/2$, together with the axial center-of-mass motion.
The compensated drive moves the common optical center frequency by 1356.0~Hz, leaving the two-tone separation unchanged.
About 80\% of this shift comes from far-detuned dipole coupling to the $P_{1/2}$ and $P_{3/2}$ levels, which enters as effective light shifts of the modeled levels.
The calculation also includes the time-dependent light shifts from the beating of the two tones on spectator transitions, and the second-order couplings between modeled levels through common virtual states.

The spin-conditioned displacement in Fig.~\ref{fig:gate}(b) is
\begin{equation}
\alpha=\frac{\langle S_{\mathrm{axis}}a_{\mathrm{rot}}\rangle}{\langle S_{\mathrm{axis}}^2\rangle}.
\end{equation}
Here $S_{\mathrm{axis}}$ sums the two optical qubit Pauli operators along the axes set by the drive phases, with zero action on the other internal levels.
The operator $a_{\mathrm{rot}}$ is the mode annihilation operator in the bare-mode interaction picture.
The intended near-resonant spin-dependent force alone gives the slow-force reference in Fig.~\ref{fig:gate},
\begin{equation}
\alpha_{\mathrm{ref}}(t)=\frac{\eta\Omega}{2\delta}\left(e^{-i\delta t}-1\right).
\end{equation}
Here $\eta$ is the Lamb--Dicke parameter, and $\Omega$ and $\delta$ are angular frequencies corresponding to the Rabi frequency and sideband detuning in Table~\ref{tab:ca_gates}.

For Fig.~\ref{fig:gate}(c), $\mathcal E(t)$ maps two-qubit inputs to the modeled internal space after tracing out motion. Both drives are compared with the same target $U_{\mathrm{MS}}=\exp[-i(\pi/4)\sigma_{\phi_1}\otimes\sigma_{\phi_2}]$ in the continuous-drive frame, with the target output embedded in the modeled internal space. Here $\sigma_\phi=\cos\phi\,X+\sin\phi\,Y$ on the ordered basis $(g,e)$, and $\phi_2=-\phi_1=2\pi\times0.414992972$.

We evaluate the half diamond distance by semidefinite programming~\cite{Watrous2009Diamond} and plot the dual upper values. The endpoint primal--dual gaps are below $5.6\times10^{-5}$ for both drives.

\subsection{Processes and readout for the correction round}

The round uses MS processes calculated for the eight-ion axial center-of-mass mode and the light-shifted optical frequency at the working point in Table~\ref{tab:ca_gates}.
Their internal input and output spaces include the two optical qubit states of the data ion and all eight $S_{1/2}$ and $D_{5/2}$ states of the ancilla.
The mode starts at mean occupation 0.05 and has an assumed heating rate of 18 quanta per second.
At each gate start time, we select the tabulated occupation nearest to the mean predicted by linear heating.
During each MS gate, equal-rate Lindblad terms for phonon creation and annihilation describe heating at this rate.
Photon recoil from the detection and reset light is not included.
An experiment would need to recool the mode after each ancilla readout, and the round does not explicitly include the time for this step.
Motion is traced out after each gate.
The thermal grid, Fock cutoffs, and checks of motional memory are given in Supplemental Material, Sec.~\ref{supp:ca_numerics}.

Detection, quench, and pump light also act on the data ions while they are shelved.
The processes for these light exposures describe population transfer, leakage, and coherent effects over the actual overlap times.
After restoration, we project each data-ion shelving process onto the optical qubit and assign the lost trace to the maximally mixed qubit state.
At restoration, we compensate the deterministic phase accumulated between the two shelved states through the subsequent control phases and output frame, using angles calculated from both the shelving pulses and the light processes and fixed before evaluating the round.
The reference and all three comparisons use the same angles.
For the calculation without phase corrections, the control program omits these angles and is compiled and emulated again, with the atomic and noise models unchanged.

Measurements on a trapped-ion processor~\cite{Pogorelov2021} guided our choice of laser linewidth and magnetic dephasing scales for the simulated calcium apparatus.
We use the reported 3.6~Hz laser linewidth for Lorentzian phase diffusion and adopt the 90~ms optical Ramsey coherence time as the Gaussian magnetic dephasing scale for the optical qubit.
Scaling the measured 18~ms ground-state Ramsey coherence time by the ratio of the ground-state to shelved-state Zeeman sensitivities gives about 30~ms for coherence between the two shelved states.
For a uniform interval of duration $t$, the optical qubit coherence decays by a factor $\exp[-\pi(3.6~\mathrm{Hz})t-(t/90~\mathrm{ms})^2]$, and coherence between the shelved states by $\exp[-(t/30.0255~\mathrm{ms})^2]$.
For $D_{5/2}$ decay to $S_{1/2}$, the branching fraction and total lifetime reported in the preprint of Shao et al.~\cite{Shao2017Lifetime} give a partial decay rate of $0.9992/(1.1652~\mathrm{s})$.
Exposure channels apply dephasing over the scheduled intervals, with decay added only where the gate or light window process has not already included it.
The exposure channels treat phase fluctuations on different ions as independent.
Within a continuous protected interval, the phase contributions accumulated in the optical qubit and shelved states are added before the Gaussian average, and separate intervals have independent phase fluctuations.

Removing exposure noise eliminates these exposure channels but leaves decay inside local processes and the separate terms covering short gaps at operation boundaries unchanged.
Idealizing shelving replaces all 48 data-ion intervals from hiding through restoration, including the overlapping light window dynamics, and the ancilla's six hiding and six restoration operations with ideal processes.
Each idealized data interval acts as the identity in the compensated frame, while the subsequent pulse phases follow the same compensation table.
Idealizing the MS gates replaces the local MS processes with their ideal counterparts.
The separate exposure channels and scheduled durations are unchanged when shelving or MS gates are idealized.

The six ancilla detection windows produce a binary syndrome record, with conditional states propagated through reset and the later checks.
Each record is obtained by thresholding Poissonian photon counts at five, with mean counts of 22 and 0.8 for the bright and dark states at the end of the window.
Population outside the ancilla optical qubit space is tracked during detection and reset.
All records contribute to the final probability without postselection.
The terminal data measurement is an ideal $X$ measurement in the optical qubit space.
For each seven-bit outcome, the decoder frame is applied to the bits, the residual $X$ stabilizer syndrome is computed, and its minimum-weight correction is applied before taking the logical parity.
The probability of odd corrected parity defines $p_{L,X}$ for the input $|+_L\rangle$.

\section{Bound on the Pauli approximation}
\label{app:ca_bound}

We bound the difference between the composed and Pauli predictions from the same tabulated local processes in Fig.~\ref{fig:round}(c), at fixed input noise, operation times, and logical failure event.
For a gate, the Pauli representation replaces the error relative to the intended Clifford operation by its Pauli mixture.
For detection and reset, it replaces the incident internal state by populations in the modeled level classes and uses the corresponding outcome and population transition probabilities.
Consecutive operations other than gates on the same support are grouped before restricting to the optical qubit space, so population that leaves this space during detection and returns during reset is included within the group.

A unit is either a gate or a consecutive group of operations other than gates on the same support.
Let $\Phi_{t,o}$ and $\Psi_{t,o}$ denote the restricted composed and Pauli maps of unit $t$ with outcome $o$.
We calculate a hybrid failure probability $p_H$ by combining the composed maps for selected units with Pauli maps for the others.
The hybrid model uses $\Phi_{t,o}$ for every gate and every group containing a shelving interval, and $\Psi_{t,o}$ for the remaining units.

The summed effect operator is $E_t^\Phi=\sum_o\Phi_{t,o}^{\dagger}(I)$, and $\delta_t^\Phi=\|I-E_t^\Phi\|_\infty$ measures the map's departure from trace preservation.
With analogous definitions for $\Psi$, we bound each replaced unit by
\begin{equation}
c_t=\frac{1}{2}\sum_o\|J(\Phi_{t,o}-\Psi_{t,o})\|_1
       +\max(\delta_t^\Phi,\delta_t^\Psi).
\end{equation}
Here $J$ is the unnormalized Choi matrix, $\|\cdot\|_1$ is the trace norm, and $\|\cdot\|_\infty$ is the operator norm.
For each difference map $\Delta=\Phi_{t,o}-\Psi_{t,o}$, the Choi representation of the diamond norm~\cite{Watrous2013Simpler} gives $\|\Delta\|_\diamond\leq\|J(\Delta)\|_1$.
The first term in $c_t$ therefore bounds the trace distance between the two outputs when the outcome is recorded and a reference system is included.
The second term accounts for trace loss upon restriction.

Telescoping the sequence bounds the difference in final failure probability between the hybrid and restricted composed models by the sum of $c_t$ over replaced units.
With a numerical allowance of $10^{-14}$ per positive local remainder, their sum is $R\simeq8.39024\times10^{-5}$.
The additional restriction of the composed model gives a trace-defect sum $L\simeq3.34889\times10^{-9}$.
Together these give $|p_H-p_{L,X}^{\mathrm{composed}}|\leq R+L$.

The Pauli calculation prunes paths of small probability while recording their total weight.
If the unpruned paths have failure weight $l$ and the discarded paths have total weight $\epsilon_P$, then $p_{L,X}^{\mathrm{Pauli}}\in[l,u]$, where $u=l+\epsilon_P$.
Here $\epsilon_P$ is at most $10^{-5}$.
Combining this pruning interval with the bound on the composed probability gives the blue interval for $\Delta p_{L,X}=p_{L,X}^{\mathrm{Pauli}}-p_{L,X}^{\mathrm{composed}}$ in Fig.~\ref{fig:round}(c),
\begin{equation}
\Delta p_{L,X}\in
 [l-p_H-R-L,\ u-p_H+R+L].
\end{equation}
The orange error bars use the directly calculated composed probability and span $[l-p_{L,X}^{\mathrm{composed}},u-p_{L,X}^{\mathrm{composed}}]$, with circles marking the interval midpoints.

\bibliographystyle{apsrev4-2}
\renewcommand{\baselinestretch}{0.96}\selectfont
\bibliography{refs}

\begin{thebibliography}{34}%
\makeatletter
\providecommand \@ifxundefined [1]{%
 \@ifx{#1\undefined}
}%
\providecommand \@ifnum [1]{%
 \ifnum #1\expandafter \@firstoftwo
 \else \expandafter \@secondoftwo
 \fi
}%
\providecommand \@ifx [1]{%
 \ifx #1\expandafter \@firstoftwo
 \else \expandafter \@secondoftwo
 \fi
}%
\providecommand \natexlab [1]{#1}%
\providecommand \enquote  [1]{``#1''}%
\providecommand \bibnamefont  [1]{#1}%
\providecommand \bibfnamefont [1]{#1}%
\providecommand \citenamefont [1]{#1}%
\providecommand \href@noop [0]{\@secondoftwo}%
\providecommand \href [0]{\begingroup \@sanitize@url \@href}%
\providecommand \@href[1]{\@@startlink{#1}\@@href}%
\providecommand \@@href[1]{\endgroup#1\@@endlink}%
\providecommand \@sanitize@url [0]{\catcode `\\12\catcode `\$12\catcode `\&12\catcode `\#12\catcode `\^12\catcode `\_12\catcode `\%12\relax}%
\providecommand \@@startlink[1]{}%
\providecommand \@@endlink[0]{}%
\providecommand \url  [0]{\begingroup\@sanitize@url \@url }%
\providecommand \@url [1]{\endgroup\@href {#1}{\urlprefix }}%
\providecommand \urlprefix  [0]{URL }%
\providecommand \Eprint [0]{\href }%
\providecommand \doibase [0]{https://doi.org/}%
\providecommand \selectlanguage [0]{\@gobble}%
\providecommand \bibinfo  [0]{\@secondoftwo}%
\providecommand \bibfield  [0]{\@secondoftwo}%
\providecommand \translation [1]{[#1]}%
\providecommand \BibitemOpen [0]{}%
\providecommand \bibitemStop [0]{}%
\providecommand \bibitemNoStop [0]{.\EOS\space}%
\providecommand \EOS [0]{\spacefactor3000\relax}%
\providecommand \BibitemShut  [1]{\csname bibitem#1\endcsname}%
\let\auto@bib@innerbib\@empty
\bibitem [{\citenamefont {Li}\ \emph {et~al.}(2022)\citenamefont {Li}, \citenamefont {Ahmed}, \citenamefont {Saraogi}, \citenamefont {Lambert}, \citenamefont {Nori}, \citenamefont {Pitchford},\ and\ \citenamefont {Shammah}}]{Li2022qutip}%
  \BibitemOpen
  \bibfield  {author} {\bibinfo {author} {\bibfnamefont {B.}~\bibnamefont {Li}}, \bibinfo {author} {\bibfnamefont {S.}~\bibnamefont {Ahmed}}, \bibinfo {author} {\bibfnamefont {S.}~\bibnamefont {Saraogi}}, \bibinfo {author} {\bibfnamefont {N.}~\bibnamefont {Lambert}}, \bibinfo {author} {\bibfnamefont {F.}~\bibnamefont {Nori}}, \bibinfo {author} {\bibfnamefont {A.}~\bibnamefont {Pitchford}},\ and\ \bibinfo {author} {\bibfnamefont {N.}~\bibnamefont {Shammah}},\ }\href {https://doi.org/10.22331/q-2022-01-24-630} {\bibfield  {journal} {\bibinfo  {journal} {Quantum}\ }\textbf {\bibinfo {volume} {6}},\ \bibinfo {pages} {630} (\bibinfo {year} {2022})},\ \Eprint {https://arxiv.org/abs/2105.09902} {arXiv:2105.09902 [quant-ph]} \BibitemShut {NoStop}%
\bibitem [{\citenamefont {Heu{\ss}en}\ \emph {et~al.}(2023)\citenamefont {Heu{\ss}en}, \citenamefont {Postler}, \citenamefont {Rispler}, \citenamefont {Pogorelov}, \citenamefont {Marciniak}, \citenamefont {Monz}, \citenamefont {Schindler},\ and\ \citenamefont {M{\"u}ller}}]{Heussen2023}%
  \BibitemOpen
  \bibfield  {author} {\bibinfo {author} {\bibfnamefont {S.}~\bibnamefont {Heu{\ss}en}}, \bibinfo {author} {\bibfnamefont {L.}~\bibnamefont {Postler}}, \bibinfo {author} {\bibfnamefont {M.}~\bibnamefont {Rispler}}, \bibinfo {author} {\bibfnamefont {I.}~\bibnamefont {Pogorelov}}, \bibinfo {author} {\bibfnamefont {C.~D.}\ \bibnamefont {Marciniak}}, \bibinfo {author} {\bibfnamefont {T.}~\bibnamefont {Monz}}, \bibinfo {author} {\bibfnamefont {P.}~\bibnamefont {Schindler}},\ and\ \bibinfo {author} {\bibfnamefont {M.}~\bibnamefont {M{\"u}ller}},\ }\href {https://doi.org/10.1103/PhysRevA.107.042422} {\bibfield  {journal} {\bibinfo  {journal} {Physical Review A}\ }\textbf {\bibinfo {volume} {107}},\ \bibinfo {pages} {042422} (\bibinfo {year} {2023})}\BibitemShut {NoStop}%
\bibitem [{\citenamefont {Kasprowicz}\ \emph {et~al.}(2020)\citenamefont {Kasprowicz}, \citenamefont {Kulik}, \citenamefont {Gaska}, \citenamefont {Przywozki}, \citenamefont {Pozniak}, \citenamefont {Jarosinski}, \citenamefont {Britton}, \citenamefont {Harty}, \citenamefont {Balance}, \citenamefont {Zhang}, \citenamefont {Nadlinger}, \citenamefont {Slichter}, \citenamefont {Allcock}, \citenamefont {Bourdeauducq},\ and\ \citenamefont {J\"ordens}}]{kasprowicz2020}%
  \BibitemOpen
  \bibfield  {author} {\bibinfo {author} {\bibfnamefont {G.}~\bibnamefont {Kasprowicz}}, \bibinfo {author} {\bibfnamefont {P.}~\bibnamefont {Kulik}}, \bibinfo {author} {\bibfnamefont {M.}~\bibnamefont {Gaska}}, \bibinfo {author} {\bibfnamefont {T.}~\bibnamefont {Przywozki}}, \bibinfo {author} {\bibfnamefont {K.}~\bibnamefont {Pozniak}}, \bibinfo {author} {\bibfnamefont {J.}~\bibnamefont {Jarosinski}}, \bibinfo {author} {\bibfnamefont {J.~W.}\ \bibnamefont {Britton}}, \bibinfo {author} {\bibfnamefont {T.}~\bibnamefont {Harty}}, \bibinfo {author} {\bibfnamefont {C.}~\bibnamefont {Balance}}, \bibinfo {author} {\bibfnamefont {W.}~\bibnamefont {Zhang}}, \bibinfo {author} {\bibfnamefont {D.}~\bibnamefont {Nadlinger}}, \bibinfo {author} {\bibfnamefont {D.}~\bibnamefont {Slichter}}, \bibinfo {author} {\bibfnamefont {D.}~\bibnamefont {Allcock}}, \bibinfo {author} {\bibfnamefont {S.}~\bibnamefont {Bourdeauducq}},\ and\ \bibinfo {author} {\bibfnamefont {R.}~\bibnamefont {J\"ordens}},\ }in\ \href
  {https://doi.org/10.1364/QUANTUM.2020.QTu8B.14} {\emph {\bibinfo {booktitle} {OSA Quantum 2.0 Conf.}}}\ (\bibinfo  {publisher} {Optica Publishing Group},\ \bibinfo {year} {2020})\ p.\ \bibinfo {pages} {QTu8B.14}\BibitemShut {NoStop}%
\bibitem [{Ion()}]{IonSimDocumentation}%
  \BibitemOpen
  \href {https://ions.berkeley.edu/IonSim.jl/index.html} {\bibinfo {title} {{IonSim.jl} documentation}},\ \bibinfo {howpublished} {Official software documentation},\ \bibinfo {note} {accessed 26 October 2026}\BibitemShut {NoStop}%
\bibitem [{\citenamefont {Schindler}\ \emph {et~al.}(2013)\citenamefont {Schindler}, \citenamefont {Nigg}, \citenamefont {Monz}, \citenamefont {Barreiro}, \citenamefont {Martinez}, \citenamefont {Wang}, \citenamefont {Quint}, \citenamefont {Brandl}, \citenamefont {Nebendahl}, \citenamefont {Roos}, \citenamefont {Chwalla}, \citenamefont {Hennrich},\ and\ \citenamefont {Blatt}}]{Schindler2013Processor}%
  \BibitemOpen
  \bibfield  {author} {\bibinfo {author} {\bibfnamefont {P.}~\bibnamefont {Schindler}}, \bibinfo {author} {\bibfnamefont {D.}~\bibnamefont {Nigg}}, \bibinfo {author} {\bibfnamefont {T.}~\bibnamefont {Monz}}, \bibinfo {author} {\bibfnamefont {J.~T.}\ \bibnamefont {Barreiro}}, \bibinfo {author} {\bibfnamefont {E.}~\bibnamefont {Martinez}}, \bibinfo {author} {\bibfnamefont {S.~X.}\ \bibnamefont {Wang}}, \bibinfo {author} {\bibfnamefont {S.}~\bibnamefont {Quint}}, \bibinfo {author} {\bibfnamefont {M.~F.}\ \bibnamefont {Brandl}}, \bibinfo {author} {\bibfnamefont {V.}~\bibnamefont {Nebendahl}}, \bibinfo {author} {\bibfnamefont {C.~F.}\ \bibnamefont {Roos}}, \bibinfo {author} {\bibfnamefont {M.}~\bibnamefont {Chwalla}}, \bibinfo {author} {\bibfnamefont {M.}~\bibnamefont {Hennrich}},\ and\ \bibinfo {author} {\bibfnamefont {R.}~\bibnamefont {Blatt}},\ }\href {https://doi.org/10.1088/1367-2630/15/12/123012} {\bibfield  {journal} {\bibinfo  {journal} {New J. Phys.}\ }\textbf {\bibinfo {volume} {15}},\ \bibinfo {pages}
  {123012} (\bibinfo {year} {2013})}\BibitemShut {NoStop}%
\bibitem [{\citenamefont {Dalvi}\ \emph {et~al.}(2022)\citenamefont {Dalvi}, \citenamefont {Mazurek}, \citenamefont {Riesebos}, \citenamefont {Whitlow}, \citenamefont {Majumder},\ and\ \citenamefont {Brown}}]{Dalvi2022DPS}%
  \BibitemOpen
  \bibfield  {author} {\bibinfo {author} {\bibfnamefont {A.~S.}\ \bibnamefont {Dalvi}}, \bibinfo {author} {\bibfnamefont {F.}~\bibnamefont {Mazurek}}, \bibinfo {author} {\bibfnamefont {L.}~\bibnamefont {Riesebos}}, \bibinfo {author} {\bibfnamefont {J.}~\bibnamefont {Whitlow}}, \bibinfo {author} {\bibfnamefont {S.}~\bibnamefont {Majumder}},\ and\ \bibinfo {author} {\bibfnamefont {K.~R.}\ \bibnamefont {Brown}},\ }in\ \href {https://doi.org/10.1109/QCE53715.2022.00127} {\emph {\bibinfo {booktitle} {2022 IEEE International Conference on Quantum Computing and Engineering (QCE)}}}\ (\bibinfo  {publisher} {IEEE},\ \bibinfo {year} {2022})\ pp.\ \bibinfo {pages} {810--812}\BibitemShut {NoStop}%
\bibitem [{\citenamefont {Brown}\ \emph {et~al.}(2023)\citenamefont {Brown} \emph {et~al.}}]{Brown2023Quantinuum}%
  \BibitemOpen
  \bibfield  {author} {\bibinfo {author} {\bibfnamefont {N.~C.}\ \bibnamefont {Brown}} \emph {et~al.},\ }\href@noop {} {\bibfield  {journal} {\bibinfo  {journal} {arXiv:2310.12106}\ } (\bibinfo {year} {2023})}\BibitemShut {NoStop}%
\bibitem [{\citenamefont {Rossignolo}\ \emph {et~al.}(2026)\citenamefont {Rossignolo}, \citenamefont {Bianchet}, \citenamefont {Saha~Roy},\ and\ \citenamefont {Machnes}}]{Rossignolo2026Atomic}%
  \BibitemOpen
  \bibfield  {author} {\bibinfo {author} {\bibfnamefont {M.}~\bibnamefont {Rossignolo}}, \bibinfo {author} {\bibfnamefont {L.~C.}\ \bibnamefont {Bianchet}}, \bibinfo {author} {\bibfnamefont {A.}~\bibnamefont {Saha~Roy}},\ and\ \bibinfo {author} {\bibfnamefont {S.}~\bibnamefont {Machnes}},\ }\href {https://arxiv.org/abs/2611.09779} {\bibinfo {title} {Differentiable digital twins for optimization, calibration, and characterization of neutral-atom- and ion-based quantum computers}} (\bibinfo {year} {2026}),\ \Eprint {https://arxiv.org/abs/2611.09779} {arXiv:2611.09779 [quant-ph]} \BibitemShut {NoStop}%
\bibitem [{\citenamefont {Riesebos}\ and\ \citenamefont {Brown}(2022)}]{Riesebos2022sim}%
  \BibitemOpen
  \bibfield  {author} {\bibinfo {author} {\bibfnamefont {L.}~\bibnamefont {Riesebos}}\ and\ \bibinfo {author} {\bibfnamefont {K.~R.}\ \bibnamefont {Brown}},\ }in\ \href {https://doi.org/10.1109/QCE53715.2022.00076} {\emph {\bibinfo {booktitle} {2022 IEEE International Conference on Quantum Computing and Engineering (QCE)}}}\ (\bibinfo  {publisher} {IEEE},\ \bibinfo {year} {2022})\ pp.\ \bibinfo {pages} {535--544},\ \Eprint {https://arxiv.org/abs/2210.14364} {arXiv:2210.14364 [quant-ph]} \BibitemShut {NoStop}%
\bibitem [{\citenamefont {Sutherland}\ \emph {et~al.}(2022)\citenamefont {Sutherland}, \citenamefont {Yu}, \citenamefont {Beck},\ and\ \citenamefont {Häffner}}]{Sutherland2022}%
  \BibitemOpen
  \bibfield  {author} {\bibinfo {author} {\bibfnamefont {R.~T.}\ \bibnamefont {Sutherland}}, \bibinfo {author} {\bibfnamefont {Q.}~\bibnamefont {Yu}}, \bibinfo {author} {\bibfnamefont {K.~M.}\ \bibnamefont {Beck}},\ and\ \bibinfo {author} {\bibfnamefont {H.}~\bibnamefont {Häffner}},\ }\href {https://doi.org/10.1103/PhysRevA.105.022437} {\bibfield  {journal} {\bibinfo  {journal} {Phys. Rev. A}\ }\textbf {\bibinfo {volume} {105}},\ \bibinfo {pages} {022437} (\bibinfo {year} {2022})},\ \Eprint {https://arxiv.org/abs/2111.01913} {arXiv:2111.01913 [quant-ph]} \BibitemShut {NoStop}%
\bibitem [{\citenamefont {Kirchhoff}\ \emph {et~al.}(2025)\citenamefont {Kirchhoff}, \citenamefont {Wilhelm},\ and\ \citenamefont {Motzoi}}]{Kirchhoff2024}%
  \BibitemOpen
  \bibfield  {author} {\bibinfo {author} {\bibfnamefont {S.}~\bibnamefont {Kirchhoff}}, \bibinfo {author} {\bibfnamefont {F.~K.}\ \bibnamefont {Wilhelm}},\ and\ \bibinfo {author} {\bibfnamefont {F.}~\bibnamefont {Motzoi}},\ }\href {https://doi.org/10.1103/PRXQuantum.6.010328} {\bibfield  {journal} {\bibinfo  {journal} {PRX Quantum}\ }\textbf {\bibinfo {volume} {6}},\ \bibinfo {pages} {010328} (\bibinfo {year} {2025})},\ \Eprint {https://arxiv.org/abs/2404.17478} {arXiv:2404.17478 [quant-ph]} \BibitemShut {NoStop}%
\bibitem [{\citenamefont {Bermudez}\ \emph {et~al.}(2017)\citenamefont {Bermudez}, \citenamefont {Xu}, \citenamefont {Nigmatullin}, \citenamefont {O'Gorman}, \citenamefont {Negnevitsky}, \citenamefont {Schindler}, \citenamefont {Monz}, \citenamefont {Poschinger}, \citenamefont {Hempel}, \citenamefont {Home}, \citenamefont {Schmidt-Kaler}, \citenamefont {Biercuk}, \citenamefont {Blatt}, \citenamefont {Benjamin},\ and\ \citenamefont {Müller}}]{Bermudez2017}%
  \BibitemOpen
  \bibfield  {author} {\bibinfo {author} {\bibfnamefont {A.}~\bibnamefont {Bermudez}}, \bibinfo {author} {\bibfnamefont {X.}~\bibnamefont {Xu}}, \bibinfo {author} {\bibfnamefont {R.}~\bibnamefont {Nigmatullin}}, \bibinfo {author} {\bibfnamefont {J.}~\bibnamefont {O'Gorman}}, \bibinfo {author} {\bibfnamefont {V.}~\bibnamefont {Negnevitsky}}, \bibinfo {author} {\bibfnamefont {P.}~\bibnamefont {Schindler}}, \bibinfo {author} {\bibfnamefont {T.}~\bibnamefont {Monz}}, \bibinfo {author} {\bibfnamefont {U.~G.}\ \bibnamefont {Poschinger}}, \bibinfo {author} {\bibfnamefont {C.}~\bibnamefont {Hempel}}, \bibinfo {author} {\bibfnamefont {J.}~\bibnamefont {Home}}, \bibinfo {author} {\bibfnamefont {F.}~\bibnamefont {Schmidt-Kaler}}, \bibinfo {author} {\bibfnamefont {M.}~\bibnamefont {Biercuk}}, \bibinfo {author} {\bibfnamefont {R.}~\bibnamefont {Blatt}}, \bibinfo {author} {\bibfnamefont {S.}~\bibnamefont {Benjamin}},\ and\ \bibinfo {author} {\bibfnamefont {M.}~\bibnamefont {Müller}},\ }\href
  {https://doi.org/10.1103/PhysRevX.7.041061} {\bibfield  {journal} {\bibinfo  {journal} {Phys. Rev. X}\ }\textbf {\bibinfo {volume} {7}},\ \bibinfo {pages} {041061} (\bibinfo {year} {2017})},\ \Eprint {https://arxiv.org/abs/1705.02771} {arXiv:1705.02771 [quant-ph]} \BibitemShut {NoStop}%
\bibitem [{\citenamefont {Trout}\ \emph {et~al.}(2018)\citenamefont {Trout}, \citenamefont {Li}, \citenamefont {Gutiérrez}, \citenamefont {Wu}, \citenamefont {Wang}, \citenamefont {Duan},\ and\ \citenamefont {Brown}}]{Trout2018}%
  \BibitemOpen
  \bibfield  {author} {\bibinfo {author} {\bibfnamefont {C.~J.}\ \bibnamefont {Trout}}, \bibinfo {author} {\bibfnamefont {M.}~\bibnamefont {Li}}, \bibinfo {author} {\bibfnamefont {M.}~\bibnamefont {Gutiérrez}}, \bibinfo {author} {\bibfnamefont {Y.}~\bibnamefont {Wu}}, \bibinfo {author} {\bibfnamefont {S.-T.}\ \bibnamefont {Wang}}, \bibinfo {author} {\bibfnamefont {L.}~\bibnamefont {Duan}},\ and\ \bibinfo {author} {\bibfnamefont {K.~R.}\ \bibnamefont {Brown}},\ }\href {https://doi.org/10.1088/1367-2630/aab341} {\bibfield  {journal} {\bibinfo  {journal} {New J. Phys.}\ }\textbf {\bibinfo {volume} {20}},\ \bibinfo {pages} {043038} (\bibinfo {year} {2018})},\ \Eprint {https://arxiv.org/abs/1710.01378} {arXiv:1710.01378 [quant-ph]} \BibitemShut {NoStop}%
\bibitem [{\citenamefont {Grossman}\ \emph {et~al.}(2026)\citenamefont {Grossman}, \citenamefont {Kadish}, \citenamefont {Gazit}, \citenamefont {Ben-Kish}, \citenamefont {Ozeri},\ and\ \citenamefont {Shapira}}]{Grossman2026}%
  \BibitemOpen
  \bibfield  {author} {\bibinfo {author} {\bibfnamefont {O.}~\bibnamefont {Grossman}}, \bibinfo {author} {\bibfnamefont {Y.}~\bibnamefont {Kadish}}, \bibinfo {author} {\bibfnamefont {S.}~\bibnamefont {Gazit}}, \bibinfo {author} {\bibfnamefont {A.}~\bibnamefont {Ben-Kish}}, \bibinfo {author} {\bibfnamefont {R.}~\bibnamefont {Ozeri}},\ and\ \bibinfo {author} {\bibfnamefont {Y.}~\bibnamefont {Shapira}},\ }\href {https://arxiv.org/abs/2605.28536} {\bibinfo {title} {Trapped-ion multiqubit gates are compatible with scalable quantum error correction}} (\bibinfo {year} {2026}),\ \Eprint {https://arxiv.org/abs/2605.28536} {arXiv:2605.28536 [quant-ph]} \BibitemShut {NoStop}%
\bibitem [{\citenamefont {Jones}\ \emph {et~al.}(2026)\citenamefont {Jones}, \citenamefont {Yang},\ and\ \citenamefont {Murali}}]{WISER2026}%
  \BibitemOpen
  \bibfield  {author} {\bibinfo {author} {\bibfnamefont {S.}~\bibnamefont {Jones}}, \bibinfo {author} {\bibfnamefont {S.-q.-h.}\ \bibnamefont {Yang}},\ and\ \bibinfo {author} {\bibfnamefont {P.}~\bibnamefont {Murali}},\ }\href {https://arxiv.org/abs/2609.13546} {\bibinfo {title} {{{WISER}: Systematic Design-Space Exploration of Fault-Tolerant Global Control Trapped-Ions}}} (\bibinfo {year} {2026}),\ \Eprint {https://arxiv.org/abs/2609.13546} {arXiv:2609.13546 [quant-ph]} \BibitemShut {NoStop}%
\bibitem [{\citenamefont {Gidney}(2021)}]{Gidney2021}%
  \BibitemOpen
  \bibfield  {author} {\bibinfo {author} {\bibfnamefont {C.}~\bibnamefont {Gidney}},\ }\href {https://doi.org/10.22331/q-2021-07-06-497} {\bibfield  {journal} {\bibinfo  {journal} {Quantum}\ }\textbf {\bibinfo {volume} {5}},\ \bibinfo {pages} {497} (\bibinfo {year} {2021})},\ \Eprint {https://arxiv.org/abs/2103.02202} {arXiv:2103.02202 [quant-ph]} \BibitemShut {NoStop}%
\bibitem [{\citenamefont {Gutiérrez}\ and\ \citenamefont {Brown}(2015)}]{Gutierrez2015}%
  \BibitemOpen
  \bibfield  {author} {\bibinfo {author} {\bibfnamefont {M.}~\bibnamefont {Gutiérrez}}\ and\ \bibinfo {author} {\bibfnamefont {K.~R.}\ \bibnamefont {Brown}},\ }\href {https://doi.org/10.1103/PhysRevA.91.022335} {\bibfield  {journal} {\bibinfo  {journal} {Phys. Rev. A}\ }\textbf {\bibinfo {volume} {91}},\ \bibinfo {pages} {022335} (\bibinfo {year} {2015})},\ \Eprint {https://arxiv.org/abs/1501.00068} {arXiv:1501.00068 [quant-ph]} \BibitemShut {NoStop}%
\bibitem [{\citenamefont {LeBlond}\ \emph {et~al.}(2025)\citenamefont {LeBlond}, \citenamefont {Groszkowski}, \citenamefont {Lietz}, \citenamefont {Seck},\ and\ \citenamefont {Bennink}}]{LeBlond2025}%
  \BibitemOpen
  \bibfield  {author} {\bibinfo {author} {\bibfnamefont {T.}~\bibnamefont {LeBlond}}, \bibinfo {author} {\bibfnamefont {P.}~\bibnamefont {Groszkowski}}, \bibinfo {author} {\bibfnamefont {J.~G.}\ \bibnamefont {Lietz}}, \bibinfo {author} {\bibfnamefont {C.~M.}\ \bibnamefont {Seck}},\ and\ \bibinfo {author} {\bibfnamefont {R.~S.}\ \bibnamefont {Bennink}},\ }\href {https://doi.org/10.1103/ktb3-gcxr} {\bibfield  {journal} {\bibinfo  {journal} {Phys. Rev. Research}\ }\textbf {\bibinfo {volume} {7}},\ \bibinfo {pages} {043184} (\bibinfo {year} {2025})},\ \Eprint {https://arxiv.org/abs/2508.14227} {arXiv:2508.14227 [quant-ph]} \BibitemShut {NoStop}%
\bibitem [{\citenamefont {Vendrell}\ \emph {et~al.}(2026)\citenamefont {Vendrell}, \citenamefont {López}, \citenamefont {Dhand}, \citenamefont {Kapoor}, \citenamefont {Laureti}, \citenamefont {Massaro}, \citenamefont {Nayak}, \citenamefont {Ogloblin}, \citenamefont {Plenio}, \citenamefont {Kumar}, \citenamefont {Santandrea}, \citenamefont {Seshadri}, \citenamefont {Száva}, \citenamefont {Vincent},\ and\ \citenamefont {Weber}}]{Plaquette2026}%
  \BibitemOpen
  \bibfield  {author} {\bibinfo {author} {\bibfnamefont {R.~C.}\ \bibnamefont {Vendrell}}, \bibinfo {author} {\bibfnamefont {C.~D.}\ \bibnamefont {López}}, \bibinfo {author} {\bibfnamefont {I.}~\bibnamefont {Dhand}}, \bibinfo {author} {\bibfnamefont {K.}~\bibnamefont {Kapoor}}, \bibinfo {author} {\bibfnamefont {D.}~\bibnamefont {Laureti}}, \bibinfo {author} {\bibfnamefont {M.}~\bibnamefont {Massaro}}, \bibinfo {author} {\bibfnamefont {P.}~\bibnamefont {Nayak}}, \bibinfo {author} {\bibfnamefont {I.}~\bibnamefont {Ogloblin}}, \bibinfo {author} {\bibfnamefont {M.~B.}\ \bibnamefont {Plenio}}, \bibinfo {author} {\bibfnamefont {S.~P.}\ \bibnamefont {Kumar}}, \bibinfo {author} {\bibfnamefont {M.}~\bibnamefont {Santandrea}}, \bibinfo {author} {\bibfnamefont {V.}~\bibnamefont {Seshadri}}, \bibinfo {author} {\bibfnamefont {A.}~\bibnamefont {Száva}}, \bibinfo {author} {\bibfnamefont {T.}~\bibnamefont {Vincent}},\ and\ \bibinfo {author} {\bibfnamefont {R.}~\bibnamefont {Weber}},\ }\href
  {https://arxiv.org/abs/2607.08767} {\bibinfo {title} {Plaquette: A hardware-aware design platform for fault-tolerant quantum computers}} (\bibinfo {year} {2026}),\ \Eprint {https://arxiv.org/abs/2607.08767} {arXiv:2607.08767 [quant-ph]} \BibitemShut {NoStop}%
\bibitem [{\citenamefont {Nguyen}\ and\ \citenamefont {Dang}(2015)}]{Quynh2015Unicorn}%
  \BibitemOpen
  \bibfield  {author} {\bibinfo {author} {\bibfnamefont {A.~Q.}\ \bibnamefont {Nguyen}}\ and\ \bibinfo {author} {\bibfnamefont {H.~V.}\ \bibnamefont {Dang}},\ }\href {https://www.blackhat.com/docs/us-15/materials/us-15-Nguyen-Unicorn-Next-Generation-CPU-Emulator-Framework.pdf} {\bibinfo {title} {Unicorn: Next generation {CPU} emulator framework}},\ \bibinfo {howpublished} {Presentation at Black Hat USA 2015} (\bibinfo {year} {2015})\BibitemShut {NoStop}%
\bibitem [{\citenamefont {{Unicorn Engine contributors}}(2025)}]{Unicorn2}%
  \BibitemOpen
  \bibfield  {author} {\bibinfo {author} {\bibnamefont {{Unicorn Engine contributors}}},\ }\href {https://github.com/unicorn-engine/unicorn/releases/tag/2.1.4} {\bibinfo {title} {{Unicorn Engine}, version 2.1.4}},\ \bibinfo {howpublished} {Software release} (\bibinfo {year} {2025})\BibitemShut {NoStop}%
\bibitem [{\citenamefont {Steane}(1996)}]{Steane1996}%
  \BibitemOpen
  \bibfield  {author} {\bibinfo {author} {\bibfnamefont {A.~M.}\ \bibnamefont {Steane}},\ }\href {https://doi.org/10.1103/PhysRevLett.77.793} {\bibfield  {journal} {\bibinfo  {journal} {Phys. Rev. Lett.}\ }\textbf {\bibinfo {volume} {77}},\ \bibinfo {pages} {793} (\bibinfo {year} {1996})}\BibitemShut {NoStop}%
\bibitem [{\citenamefont {Menon}\ \emph {et~al.}(2026)\citenamefont {Menon}, \citenamefont {Straus}, \citenamefont {Tomaras}, \citenamefont {Jeanette}, \citenamefont {Sheffield}, \citenamefont {Valdez}, \citenamefont {Xie}, \citenamefont {So}, \citenamefont {Luo}, \citenamefont {Duraisamy~Suganthi}, \citenamefont {Dugan}, \citenamefont {Bado}, \citenamefont {Linke}, \citenamefont {Pagano},\ and\ \citenamefont {Zhuravel}}]{Menon2026}%
  \BibitemOpen
  \bibfield  {author} {\bibinfo {author} {\bibfnamefont {A.}~\bibnamefont {Menon}}, \bibinfo {author} {\bibfnamefont {M.}~\bibnamefont {Straus}}, \bibinfo {author} {\bibfnamefont {G.}~\bibnamefont {Tomaras}}, \bibinfo {author} {\bibfnamefont {L.}~\bibnamefont {Jeanette}}, \bibinfo {author} {\bibfnamefont {A.~X.}\ \bibnamefont {Sheffield}}, \bibinfo {author} {\bibfnamefont {D.}~\bibnamefont {Valdez}}, \bibinfo {author} {\bibfnamefont {Y.}~\bibnamefont {Xie}}, \bibinfo {author} {\bibfnamefont {V.}~\bibnamefont {So}}, \bibinfo {author} {\bibfnamefont {D.}~\bibnamefont {Luo}}, \bibinfo {author} {\bibfnamefont {M.}~\bibnamefont {Duraisamy~Suganthi}}, \bibinfo {author} {\bibfnamefont {M.}~\bibnamefont {Dugan}}, \bibinfo {author} {\bibfnamefont {P.}~\bibnamefont {Bado}}, \bibinfo {author} {\bibfnamefont {N.~M.}\ \bibnamefont {Linke}}, \bibinfo {author} {\bibfnamefont {G.}~\bibnamefont {Pagano}},\ and\ \bibinfo {author} {\bibfnamefont {R.}~\bibnamefont {Zhuravel}},\ }\href {https://doi.org/10.1103/srq8-cgnt}
  {\bibfield  {journal} {\bibinfo  {journal} {Phys. Rev. Applied}\ }\textbf {\bibinfo {volume} {26}},\ \bibinfo {pages} {044037} (\bibinfo {year} {2026})},\ \Eprint {https://arxiv.org/abs/2603.16048} {arXiv:2603.16048 [quant-ph]} \BibitemShut {NoStop}%
\bibitem [{\citenamefont {Olmschenk}\ \emph {et~al.}(2007)\citenamefont {Olmschenk}, \citenamefont {Younge}, \citenamefont {Moehring}, \citenamefont {Matsukevich}, \citenamefont {Maunz},\ and\ \citenamefont {Monroe}}]{Olmschenk2007}%
  \BibitemOpen
  \bibfield  {author} {\bibinfo {author} {\bibfnamefont {S.}~\bibnamefont {Olmschenk}}, \bibinfo {author} {\bibfnamefont {K.~C.}\ \bibnamefont {Younge}}, \bibinfo {author} {\bibfnamefont {D.~L.}\ \bibnamefont {Moehring}}, \bibinfo {author} {\bibfnamefont {D.~N.}\ \bibnamefont {Matsukevich}}, \bibinfo {author} {\bibfnamefont {P.}~\bibnamefont {Maunz}},\ and\ \bibinfo {author} {\bibfnamefont {C.}~\bibnamefont {Monroe}},\ }\href {https://doi.org/10.1103/PhysRevA.76.052314} {\bibfield  {journal} {\bibinfo  {journal} {Phys. Rev. A}\ }\textbf {\bibinfo {volume} {76}},\ \bibinfo {pages} {052314} (\bibinfo {year} {2007})}\BibitemShut {NoStop}%
\bibitem [{\citenamefont {S{\o}rensen}\ and\ \citenamefont {M{\o}lmer}(2000)}]{SorensenMolmer2000}%
  \BibitemOpen
  \bibfield  {author} {\bibinfo {author} {\bibfnamefont {A.}~\bibnamefont {S{\o}rensen}}\ and\ \bibinfo {author} {\bibfnamefont {K.}~\bibnamefont {M{\o}lmer}},\ }\href {https://doi.org/10.1103/PhysRevA.62.022311} {\bibfield  {journal} {\bibinfo  {journal} {Phys. Rev. A}\ }\textbf {\bibinfo {volume} {62}},\ \bibinfo {pages} {022311} (\bibinfo {year} {2000})}\BibitemShut {NoStop}%
\bibitem [{\citenamefont {Ryan-Anderson}\ \emph {et~al.}(2021)\citenamefont {Ryan-Anderson} \emph {et~al.}}]{RyanAnderson2021}%
  \BibitemOpen
  \bibfield  {author} {\bibinfo {author} {\bibfnamefont {C.}~\bibnamefont {Ryan-Anderson}} \emph {et~al.},\ }\href {https://doi.org/10.1103/PhysRevX.11.041058} {\bibfield  {journal} {\bibinfo  {journal} {Phys. Rev. X}\ }\textbf {\bibinfo {volume} {11}},\ \bibinfo {pages} {041058} (\bibinfo {year} {2021})},\ \Eprint {https://arxiv.org/abs/2107.07505} {arXiv:2107.07505} \BibitemShut {NoStop}%
\bibitem [{\citenamefont {Postler}\ \emph {et~al.}(2024)\citenamefont {Postler}, \citenamefont {Butt}, \citenamefont {Pogorelov}, \citenamefont {Marciniak}, \citenamefont {Heußen}, \citenamefont {Blatt}, \citenamefont {Schindler}, \citenamefont {Rispler}, \citenamefont {Müller},\ and\ \citenamefont {Monz}}]{Postler2024}%
  \BibitemOpen
  \bibfield  {author} {\bibinfo {author} {\bibfnamefont {L.}~\bibnamefont {Postler}}, \bibinfo {author} {\bibfnamefont {F.}~\bibnamefont {Butt}}, \bibinfo {author} {\bibfnamefont {I.}~\bibnamefont {Pogorelov}}, \bibinfo {author} {\bibfnamefont {C.~D.}\ \bibnamefont {Marciniak}}, \bibinfo {author} {\bibfnamefont {S.}~\bibnamefont {Heußen}}, \bibinfo {author} {\bibfnamefont {R.}~\bibnamefont {Blatt}}, \bibinfo {author} {\bibfnamefont {P.}~\bibnamefont {Schindler}}, \bibinfo {author} {\bibfnamefont {M.}~\bibnamefont {Rispler}}, \bibinfo {author} {\bibfnamefont {M.}~\bibnamefont {Müller}},\ and\ \bibinfo {author} {\bibfnamefont {T.}~\bibnamefont {Monz}},\ }\href {https://doi.org/10.1103/PRXQuantum.5.030326} {\bibfield  {journal} {\bibinfo  {journal} {PRX Quantum}\ }\textbf {\bibinfo {volume} {5}},\ \bibinfo {pages} {030326} (\bibinfo {year} {2024})},\ \Eprint {https://arxiv.org/abs/2312.09745} {arXiv:2312.09745 [quant-ph]} \BibitemShut {NoStop}%
\bibitem [{\citenamefont {Parrado-Rodríguez}\ \emph {et~al.}(2021)\citenamefont {Parrado-Rodríguez}, \citenamefont {Ryan-Anderson}, \citenamefont {Bermudez},\ and\ \citenamefont {Müller}}]{Parrado2021}%
  \BibitemOpen
  \bibfield  {author} {\bibinfo {author} {\bibfnamefont {P.}~\bibnamefont {Parrado-Rodríguez}}, \bibinfo {author} {\bibfnamefont {C.}~\bibnamefont {Ryan-Anderson}}, \bibinfo {author} {\bibfnamefont {A.}~\bibnamefont {Bermudez}},\ and\ \bibinfo {author} {\bibfnamefont {M.}~\bibnamefont {Müller}},\ }\href {https://doi.org/10.22331/q-2021-06-29-487} {\bibfield  {journal} {\bibinfo  {journal} {Quantum}\ }\textbf {\bibinfo {volume} {5}},\ \bibinfo {pages} {487} (\bibinfo {year} {2021})},\ \Eprint {https://arxiv.org/abs/2012.11366} {arXiv:2012.11366 [quant-ph]} \BibitemShut {NoStop}%
\bibitem [{\citenamefont {Wang}\ \emph {et~al.}(2026)\citenamefont {Wang}, \citenamefont {Qi}, \citenamefont {Xie}, \citenamefont {Linke},\ and\ \citenamefont {Brown}}]{Wang2026SafetyGated}%
  \BibitemOpen
  \bibfield  {author} {\bibinfo {author} {\bibfnamefont {D.}~\bibnamefont {Wang}}, \bibinfo {author} {\bibfnamefont {L.}~\bibnamefont {Qi}}, \bibinfo {author} {\bibfnamefont {Y.}~\bibnamefont {Xie}}, \bibinfo {author} {\bibfnamefont {N.~M.}\ \bibnamefont {Linke}},\ and\ \bibinfo {author} {\bibfnamefont {K.~R.}\ \bibnamefont {Brown}},\ }\href@noop {} {\bibfield  {journal} {\bibinfo  {journal} {arXiv preprint}\ } (\bibinfo {year} {2026})},\ \Eprint {https://arxiv.org/abs/2606.27231} {arXiv:2606.27231 [quant-ph]} \BibitemShut {NoStop}%
\bibitem [{\citenamefont {Zoller}\ \emph {et~al.}(1987)\citenamefont {Zoller}, \citenamefont {Marte},\ and\ \citenamefont {Walls}}]{Zoller1987Jumps}%
  \BibitemOpen
  \bibfield  {author} {\bibinfo {author} {\bibfnamefont {P.}~\bibnamefont {Zoller}}, \bibinfo {author} {\bibfnamefont {M.}~\bibnamefont {Marte}},\ and\ \bibinfo {author} {\bibfnamefont {D.~F.}\ \bibnamefont {Walls}},\ }\href {https://doi.org/10.1103/PhysRevA.35.198} {\bibfield  {journal} {\bibinfo  {journal} {Phys. Rev. A}\ }\textbf {\bibinfo {volume} {35}},\ \bibinfo {pages} {198} (\bibinfo {year} {1987})}\BibitemShut {NoStop}%
\bibitem [{\citenamefont {Watrous}(2009)}]{Watrous2009Diamond}%
  \BibitemOpen
  \bibfield  {author} {\bibinfo {author} {\bibfnamefont {J.}~\bibnamefont {Watrous}},\ }\href {https://doi.org/10.4086/toc.2009.v005a011} {\bibfield  {journal} {\bibinfo  {journal} {Theory of Computing}\ }\textbf {\bibinfo {volume} {5}},\ \bibinfo {pages} {217} (\bibinfo {year} {2009})}\BibitemShut {NoStop}%
\bibitem [{\citenamefont {Pogorelov}\ \emph {et~al.}(2021)\citenamefont {Pogorelov} \emph {et~al.}}]{Pogorelov2021}%
  \BibitemOpen
  \bibfield  {author} {\bibinfo {author} {\bibfnamefont {I.}~\bibnamefont {Pogorelov}} \emph {et~al.},\ }\href {https://doi.org/10.1103/PRXQuantum.2.020343} {\bibfield  {journal} {\bibinfo  {journal} {PRX Quantum}\ }\textbf {\bibinfo {volume} {2}},\ \bibinfo {pages} {020343} (\bibinfo {year} {2021})}\BibitemShut {NoStop}%
\bibitem [{\citenamefont {Shao}\ \emph {et~al.}(2017)\citenamefont {Shao}, \citenamefont {Huang}, \citenamefont {Guan}, \citenamefont {Li}, \citenamefont {Shi},\ and\ \citenamefont {Gao}}]{Shao2017Lifetime}%
  \BibitemOpen
  \bibfield  {author} {\bibinfo {author} {\bibfnamefont {H.}~\bibnamefont {Shao}}, \bibinfo {author} {\bibfnamefont {Y.}~\bibnamefont {Huang}}, \bibinfo {author} {\bibfnamefont {H.}~\bibnamefont {Guan}}, \bibinfo {author} {\bibfnamefont {C.}~\bibnamefont {Li}}, \bibinfo {author} {\bibfnamefont {T.}~\bibnamefont {Shi}},\ and\ \bibinfo {author} {\bibfnamefont {K.}~\bibnamefont {Gao}},\ }\href {https://doi.org/10.1103/PhysRevA.95.053415} {\bibfield  {journal} {\bibinfo  {journal} {Phys. Rev. A}\ }\textbf {\bibinfo {volume} {95}},\ \bibinfo {pages} {053415} (\bibinfo {year} {2017})},\ \Eprint {https://arxiv.org/abs/1609.04177} {arXiv:1609.04177 [physics.atom-ph]} \BibitemShut {NoStop}%
\bibitem [{\citenamefont {Watrous}(2013)}]{Watrous2013Simpler}%
  \BibitemOpen
  \bibfield  {author} {\bibinfo {author} {\bibfnamefont {J.}~\bibnamefont {Watrous}},\ }\href {https://doi.org/10.4086/cjtcs.2013.008} {\bibfield  {journal} {\bibinfo  {journal} {Chicago Journal of Theoretical Computer Science}\ }\textbf {\bibinfo {volume} {2013}},\ \bibinfo {eid} {8} (\bibinfo {year} {2013})}\BibitemShut {NoStop}%
\end{thebibliography}%
\renewcommand{\baselinestretch}{1}\selectfont

\clearpage
\onecolumngrid
\begin{center}
\textbf{Supplemental Material}\\[4pt]
A trapped-ion simulation stack driven by timing-accurate ARTIQ emulation
\end{center}
\setcounter{section}{0}
\setcounter{table}{0}
\renewcommand{\thesection}{S\arabic{section}}
\renewcommand{\thetable}{S\Roman{table}}
\renewcommand{\theequation}{S\arabic{equation}}

\refstepcounter{section}\label{supp:yb_inputs}
\section*{\thesection. Ytterbium inputs and data analysis}

\subsection{Microwave calibration and control comparisons}

Table~\ref{tab:yb_inputs} gives the microwave and readout inputs for the coherent experiments in Figs.~\ref{fig:paths}--\ref{fig:physics}.
An earlier calibration measured the pulse duration losses with the microwave drive starting 2~$\mu$s after optical pumping.
A later calibration covered delays of 3--30.6~$\mu$s for the $\pi$ transition and a delay of 30.6~$\mu$s for $\sigma^+$.
The Ramsey, interference, and feedback calculations use losses matched to their pulse delays, while separate Rabi scans determine the dressing losses.
For the central pulse in Fig.~\ref{fig:physics}(a)--(d), the program adds $t_0=1.6192~\mu$s to the nominal duration, while the later calibration sets the modeled loss to $0.242~\mu$s.

\begin{table}[htbp]
\caption{Microwave and readout inputs for the coherent single-ion comparisons. The $\pi$ and $\sigma^+$ resonances, $f_{\pi}$ and $f_{+}$, are synthesizer frequencies before mixing with the 12.442812~GHz local oscillator. Rabi periods satisfy $\Omega/2\pi=1/T$. Uncertainties are taken from the calibration records. The final group lists inputs shared across acquisitions.}
\label{tab:yb_inputs}
\centering
\begin{tabular}{p{0.24\textwidth}p{0.49\textwidth}p{0.20\textwidth}}
\toprule
Experiment and quantity & Value & Basis \\
\midrule
\multicolumn{3}{l}{\textit{Ramsey phases and four interference fringes, Figs.~\ref{fig:paths} and \ref{fig:physics}(a)--(d)}} \\
Ramsey resonances & $f_{\pi}=200.0079419\pm0.0000033$~MHz, $f_{+}=207.0328220\pm0.0000141$~MHz & Ramsey calibration \\
Fringe $\sigma^+$ resonances, MHz & $207.0328204\pm0.0000165$,\newline $207.0329245\pm0.0000149$,\newline $207.0329367\pm0.0000141$,\newline $207.0329227\pm0.0000250$,\newline for $\beta/\pi=1,2,3,4$, respectively & Before each fringe \\
Rabi periods, $T_{\pi},T_{+}$ & $53.730\pm0.128,\ 96.180\pm0.420$~$\mu$s & Rabi scans \\
Program duration correction & $t_0=1.6192\pm0.3375$~$\mu$s, with the central value added to the nominal $\pi$ transition pulse duration & Early Rabi fit \\
Readout errors & $\Pr(\mathrm{bright}\mid F=0)=0.0115$, $\Pr(\mathrm{dark}\mid F=1)=0.0485$, 1~ms window & Independent histograms \\
\midrule
\multicolumn{3}{l}{\textit{Interference pulse area scan, Fig.~\ref{fig:physics}(e)}} \\
Resonances, MHz & $f_{\pi}=200.0079583\pm0.0000028$.\newline $f_{+}=207.0394987\pm0.0000152$,\newline $207.0395291\pm0.0000152$,\newline $207.0394805\pm0.0000165$ in the three segments & Segment-matched Ramsey scans \\
Rabi frequencies, $\Omega_{\pi,+}/2\pi$ & $18.578\pm0.039,\ 10.596\pm0.116$~kHz & $\pi$ transition scan and later $\sigma^+$ calibration \\
Readout errors & $\Pr(\mathrm{bright}\mid F=0)=0.0260$, $\Pr(\mathrm{dark}\mid F=1)=0.0465$ & Shared readout calibration \\
\midrule
\multicolumn{3}{l}{\textit{Dressing light shifts, Fig.~\ref{fig:blind}}} \\
Resonances, MHz & $f_{\pi}=200.0079567\pm0.0000027$.\newline $f_{+}=207.0377405\pm0.0000232$,\newline $207.0378369\pm0.0000159$,\newline $207.0378369\pm0.0000159$,\newline $207.0375659\pm0.0000155$ for one to four pulses, respectively & Ramsey scans by block \\
Rabi periods, $T_{\pi},T_{+}$ & $56.054\pm0.137,\ 102.042\pm0.460$~$\mu$s & Rabi scans \\
Pulse duration losses & $\pi$ transition $0.436\pm0.355$~$\mu$s, dressing $0.257\pm0.670$~$\mu$s & Same day's Rabi fits \\
Dressing settings & One to four 250~$\mu$s pulses at $f_{+}\pm1$~MHz & Program settings \\
\midrule
\multicolumn{3}{l}{\textit{Shared microwave calibrations and model assumptions}} \\
Pulse duration losses & $\pi$: $1.090\pm0.080$, $0.242\pm0.060$~$\mu$s. $\sigma^+$: $1.029\pm0.205$, $0.280\pm0.203$~$\mu$s & Early and late delay scans \\
Magnetic noise & $\sigma_B=0.0944$~mG, from $T_{2,+}^{*}=1.70\pm0.13$~ms & Gaussian Ramsey envelope \\
Microwave polarization & $|\Omega_{-}/\Omega_{+}|=0.9625\pm0.0078$, relative signs $(+,+,-)$ for the $\sigma^-,\pi,\sigma^+$ field components & Rabi ratio, assumed phases \\
\bottomrule
\end{tabular}
\end{table}

The timing comparison uses 128 recorded trial windows from each of two compiled Ramsey programs.
We compare channel identifiers, relative event times, device addresses, and data words, including the photon counter gate commands, with the simulated detector input set to zero.

\subsection{Fringe fits and uncertainty estimates}

We extract fringe phases by fitting the measured bright probabilities to $P(\varphi)=B+A\cos(2\pi\varphi+\theta)$, with offset $B$, amplitude $A$, scanned pulse phase $\varphi$ in turns, and fringe phase $\theta$ in radians.
For the reset series sampled in 8~ns steps, the programmed synthesizer frequency determines the phase branches used for unwrapping.
The residual error bars in Fig.~\ref{fig:paths} combine measured and predicted phase uncertainties in quadrature.

Measured probability uncertainties are binomial standard errors, propagated to the signed contrast in Fig.~\ref{fig:physics}(e).
Measured residual fringe amplitudes are obtained from the same cosine fits, with fit standard errors.
The band half widths and predicted amplitude ranges in Fig.~\ref{fig:physics} combine calibration uncertainties and the noise-induced shift in quadrature.
The noise term is the change from the noiseless prediction to the prediction averaged over magnetic noise.

\subsection{Photon-count feedback inputs and statistics}

Table~\ref{tab:yb_detection_inputs} gives the field, collection, and pulse parameters for the measurement model in Appendix~\ref{app:yb_detection}.
We estimate the bright probabilities conditioned on $k_1\leq1$ from 14987 selected trials out of 20000 trials for 100~$\mu$s windows and 97 selected trials out of 2000 trials for 1~ms windows.
Measurement uncertainties are binomial standard errors.
We obtain prediction uncertainties by propagating the detection intensity uncertainties at fixed collection efficiency and background.

\begin{table}[htbp]
\caption{Inputs for the photon-count feedback comparison in Table~\ref{tab:yb_feedback}. Paired values are ordered as the 100~$\mu$s and 1~ms runs. Uncertainties are taken from the calibration records.}
\label{tab:yb_detection_inputs}
\centering
\begin{tabular}{p{0.24\textwidth}p{0.49\textwidth}p{0.20\textwidth}}
\toprule
Quantity & Value & Basis \\
\midrule
369~nm intensity & $1232\pm128,\ 1371\pm114$~W/m$^2$ & Dark-state repumping calibration \\
Collection efficiency & $\eta=9.40314\times10^{-4}$, shared by both runs & Bright histogram calibration \\
Background rate & $17.7\pm1.2,\ 24.5$~s$^{-1}$ & Background histogram fits \\
$\pi$ transition Rabi period & $56.054\pm0.137,\ 56.5592$~$\mu$s & Each run's Rabi calibration \\
Conditional pulse & Duration $28.269,\ 28.522$~$\mu$s, starts 30~$\mu$s after the first window, second window starts 2~$\mu$s after the pulse & Program settings \\
Magnetic field and 369~nm probe & $B=5.02$~G, linear polarization at $53^\circ$ to $B$, transverse propagation, $\Delta/2\pi=+1$~MHz, cooling sideband off & Shared field calibration and nominal optical settings \\
935~nm repumping & $P=100$~$\mu$W, $w=44$~$\mu$m, linear polarization at $56.25^\circ$ to $B$. Carrier and 3.069~GHz sideband intensities $0.78,\ 0.107$ times $2P/(\pi w^2)$, both taken resonant & Assumed field at the ion \\
\bottomrule
\end{tabular}
\end{table}

\clearpage
\refstepcounter{section}\label{supp:ca_numerics}
\section*{\thesection. Calcium numerical settings and motional memory}

\subsection{Motional basis and thermal grid}

The two-ion calculation in Fig.~\ref{fig:gate} uses a motional basis with occupations from zero to 32.
For the correction round in Fig.~\ref{fig:round}, local MS processes are tabulated at thermal mean occupations 0.05, 0.117744, and 0.185489, with maximum Fock occupations 16, 16, and 19, respectively.
The selection rule based on heating is specified in Appendix~\ref{app:ca_processes}.

\subsection{Checks of motional memory}

To examine the gatewise treatment of motion, we compare two successive 249~$\mu$s MS gates sharing an ancilla, with shared or reset motion between the gates.
Motion starts at thermal mean occupation 0.05.
The shared mode evolves freely during the 3.11~$\mu$s interval between gates, while the intervening dressing operations are represented by their local internal maps.
For one tested basis-state input, the output internal states differ by a trace distance of $1.73\times10^{-5}$, changing by 0.24\% when the maximum Fock occupation increases from 11 to 15.

An auxiliary calculation propagates a shared motional mode across carrier and shelving pulses, while keeping the local MS, dressing, and global light window processes of the round in Fig.~\ref{fig:round}. The mode starts in the vacuum state, with its basis restricted to occupations zero and one. We average its phase evolution between pulse groups over a quasistatic Gaussian frequency offset with standard deviation 90~Hz, using 24-point Gauss--Hermite quadrature. Overlapping pulses are propagated jointly, with a cluster expansion for the two largest groups.

Accounting for this memory lowers the logical failure probability by approximately $1.39\times10^{-3}$, or 4.7\% of this calculation's reset-motion reference. Increasing the cluster size limits for the two largest groups from three pulses each to five and four, respectively, changes this difference by about $9\times10^{-8}$. Increasing the quadrature from six to 24 points changes it by $7.3\times10^{-6}$.
Because this auxiliary calculation uses a different motional basis and a different initial motional state from the round in Fig.~\ref{fig:round}, this difference is not a correction to the logical failure probabilities reported there, for which the effect of resetting motion is not bounded.
\end{document}